%% file: main.tex
\documentclass[11pt]{article}
\usepackage[T1]{fontenc}
\usepackage{lmodern,amsmath,amssymb,amsthm,mathtools}
\numberwithin{equation}{section}
\usepackage[margin=1.07in]{geometry}
\usepackage{xcolor}
\usepackage[colorlinks=true,linkcolor=blue!50!black,citecolor=blue!50!black,urlcolor=blue!50!black]{hyperref}
\newtheorem{theorem}{Theorem}[section]
\newtheorem{lemma}[theorem]{Lemma}
\newtheorem{proposition}[theorem]{Proposition}
\newtheorem{corollary}[theorem]{Corollary}
\theoremstyle{remark}
\newtheorem{remark}[theorem]{Remark}
\DeclareMathOperator{\SR}{SR}
\title{Approximate slice rank at finite and infinite places}
\author{Ruiqing Yan \qquad Ting Gan\thanks{Corresponding author.}\\[4pt]
\small School of Computer Science, Wuhan University, Wuhan, China\\
\small\texttt{yanruiqing@whu.edu.cn}\qquad\texttt{ganting@whu.edu.cn}}
\hypersetup{pdfauthor={Ruiqing Yan and Ting Gan},pdftitle={Approximate slice rank at finite and infinite places}}
\date{}
\begin{document}
\maketitle
\begin{abstract}
We determine the exponential growth rate of the least slice rank
needed to approximate tensor powers. At a prime $\ell$ we work
modulo $\ell^{q_N}$ with $q_N\ge1$ and $q_N/N$ converging to a
finite limit. For unit complex tensors we allow Frobenius errors
$0<\delta_N<1$ with $-N^{-1}\log\delta_N$ converging to a finite
limit and $-\log(1-\delta_N^2)=o(N)$.
For each product basis on one copy, we maximize
the least marginal entropy of a law on the nonzero coefficients
subject to a precision budget. The infimum over bases gives the
exact rate. The cost is an expected valuation at a prime and half
the relative entropy with respect to the squared coefficients of
the unit tensor at infinity.

For a primitive integer tensor $T$, let $b_v(s)$ be the least
precision budget at place $v$ that forces rate $s$, using $T/\|T\|_2$ at infinity. Whenever $b_\infty(s)$ is finite, we prove
$b_\infty(s)+\sum_\ell(\log\ell)b_\ell(s)\le\log\|T\|_2-s/2$.
We compute the full-rate threshold for finite group multiplication
tensors from the character degrees. For tensors of order at least three,
equality in the budget bound at full entropy characterizes abelian
groups. At a prime $\ell$ we also
determine the entire curve for semidirect products of a group of
order prime to $\ell$ by an elementary abelian $\ell$-group.

For every complex pure state, the measurement upper bound of
Bug\'ar and Vrana equals Vrana's logarithmic entanglement functional
on one copy. The total loss in the local-contraction lower bound
is either zero on all powers or of order $\log N$ on $N$ copies.
In the latter case we determine the leading coefficient when the
active local surprisals of the optimally scaled state have
covariance rank one.
\end{abstract}

\section{Introduction}
Consider the diagonal matrix with entries $1$ and a prime $\ell$. Its $N$th tensor power has $\binom Nj$ diagonal entries equal to $\ell^j$. Modulo $\ell^q$ we can discard those with $j\ge q$. To see that this is optimal, restrict to the retained square block. Dividing each row by its diagonal entry leaves the identity modulo $\ell$ for every admissible approximation. For positive integral $q$ with $q/N\to a$ the resulting exponent is the binary entropy at $\min(a,1/2)$.

For tensors of order at least three, different slices can single out different legs. The subspace on each leg can mix all $N$ copies. There is no fixed list of diagonal entries to count. We ask how much precision is required to rule out a slice approximation of a given exponential size. The same question makes sense over the complex numbers, where we measure the error in Frobenius norm.

\paragraph{One copy determines the rate.}
Fix a product basis on one copy and put a probability law on the
nonzero coefficients. At a prime, the cost of the law is the mean
valuation. At infinity, it is half the relative entropy with respect
to the squared coefficients of the unit tensor. For a fixed budget,
maximize the least of the marginal entropies and then take the
infimum over bases. Theorem~\ref{thm:curve} identifies this number
with the limiting log slice rank per copy. The upper bound follows
by grouping words by empirical distribution. The lower bound must
also account for bases that mix the copies. It uses determinants
that survive reduction at a prime and typical subspaces of a
rescaled state at infinity.

\paragraph{A common target across places.}
At each place, one tuple of ordered probability vectors can impose
the required entropy bounds in every basis by majorization
(Theorem~\ref{thm:common}). We can then test the same tuple at
different places using a single integer pairing. The resulting
budget inequality~\eqref{eq:budget} is sharp for integer diagonals
at full entropy. For group multiplication tensors of order at least
three, equality at full entropy characterizes abelian groups
(Corollary~\ref{cor:group-equality}). The approximants at different
places may be chosen independently.

\paragraph{The cost of using finitely many copies.}
At infinity a weighted version of the optimization is a measurement bound in quantum information theory. Bug\'ar and Vrana \cite{BV} showed that the measurement and contraction bounds converge after regularization to the same spectral functional, with a total gap at most logarithmic in the number of copies. We show that the measurement bound is exact on one copy. For contractions we give an eigenvector criterion for equality and prove that whenever it fails the logarithmic order is necessary. When the active local surprisals of the optimally scaled state
have covariance rank one and the loss is nonzero, its leading
coefficient is $(t+\beta)/2$. Here $t=\alpha/(1-\alpha)$ for
$0<\alpha<1$, and $\beta$ is the total weight of the legs from
which one can recover the weighted sum of surprisals by a local
measurement. Even at rank one, this coefficient varies continuously
across examples (Theorem~\ref{thm:readable-loss} and
Remark~\ref{ex:readable-continuum}).
Section~\ref{sec:bv} gives a direct proof and an error certificate for any proposed scaling. The measurement formula and loss estimates there are independent of the arithmetic arguments.

\subsection{Local costs}
Let $T$ be a nonzero tensor of order $k\ge2$ with finite leg dimensions $d_i$. A leg is one tensor factor. The product $T\boxtimes S$ pairs
corresponding legs of two tensors of the same order, so its $i$th
leg is $V_i\otimes W_i$ if the original legs are $V_i$ and $W_i$.
All logarithms are natural. We write $\|\cdot\|_2$ for the Frobenius
norm, also denoted by $\|\cdot\|_F$ in Section~\ref{sec:bv}. At a finite place $v=\ell$ we use $\mathbb Q_\ell$ and the valuation $v(\ell)=1$. For basis optimization we allow the algebraic closure with valuation ring $\mathcal O$ and take $B_i\in{\rm GL}_{d_i}(\mathcal O)$. At infinity we use complex spaces with Hermitian metrics and unitary $B_i$. Write $BT=(\bigotimes_i B_i)T$. For a probability law $P$ on its nonzero entries with marginals $P_i$ put
\[
 C_B(P)=
 \begin{cases}
 \sum_e P(e)v((BT)_e),&v=\ell,\\
 \frac12\sum_e P(e)\log(P(e)/|(BT)_e|^2),&v=\infty .
 \end{cases}
\]
At infinity the reference masses need not sum to one. Let $p_i$ be a decreasing probability vector (ties allowed). Write $m_i\preceq p_i$ if, after decreasing rearrangement, every prefix of $m_i$ has sum at most that of the corresponding prefix of $p_i$. Define
\[
 \Gamma_v(T,p)=\sup_B\min_{P:\,P_i\preceq p_i\ \forall i} C_B(P),
 \quad
 \mathcal R_v(T)=\bigcap_B\{(h,c):\exists P,\ H(P_i)\ge h_i\ \forall i,\ C_B(P)\le c\}.
\]
Here $H(P)=-\sum_e P(e)\log P(e)$ with $0\log0=0$.
An infeasible minimum is infinite. The order of the quantifiers
matters. The target $p$ in $\Gamma_v(T,p)$ is fixed across all
bases, but the witnessing law $P$ may depend on the basis.

 For each fixed basis the supported probability simplex is compact,
the cost is continuous and convex on that simplex, and the marginal
entropies are continuous and concave. The corresponding region is
convex by mixing witnessing laws. It is closed because along any
convergent sequence of parameter tuples we may pass to a convergent
subsequence of witnessing laws and retain all inequalities in the
limit. Intersecting over bases preserves both properties. The
entropy thresholds are unbounded below and the cost threshold is
unbounded above.

The costs above use $T$ as given. In particular, with
$\widehat T=T/\|T\|_2$,
$\Gamma_\infty(\widehat T,p)=\Gamma_\infty(T,p)+\log\|T\|_2$.
At a finite place multiplication by $x\ne0$ adds $v(x)$ to
$\Gamma_v$. We normalize the input for precision curves and keep
its original scale in the height inequality.

\begin{theorem}[Common targets]\label{thm:common}
For a nonzero tensor $T$, a point $(h,c)$ belongs to $\mathcal R_v(T)$ if and only if there is a tuple $p$ with $H(p_i)\ge h_i$ for every $i$ and $\Gamma_v(T,p)\le c$. At a finite place the epigraph of $\Gamma_v$ on decreasing probability vectors is a rational polyhedron. For any nonzero $S$ of the same order,
\[
 \mathcal R_v(T\boxtimes S)=\mathcal R_v(T)+\mathcal R_v(S).
\]
For a primitive integer tensor and $\Gamma_\infty(T,p)<\infty$,
\[
 \Gamma_\infty(T,p)+\sum_{\ell\ {\rm prime}}(\log\ell)\Gamma_\ell(T,p)
 \le -\tfrac12\max_i H(p_i).
\]
\end{theorem}
For the unit diagonal of size $d$ with all targets uniform this is sharp. The finite costs are nonnegative, the infinite cost is at least $-\log\sqrt d$ by nonnegativity of normalized divergence, and uniform feasibility follows from the maximally mixed one-leg marginals. The height inequality concerns separate local optima. It places no bound on the height of a simultaneous approximant.

\subsection{Precision curves}
For $X\in\bigotimes_i V_i$, a slice cover consists of subspaces $U_i\subseteq V_i$ such that
\[
    X\in\sum_{i=1}^k V_1\otimes\cdots\otimes V_{i-1}
             \otimes U_i\otimes V_{i+1}\otimes\cdots\otimes V_k .
\]
Its cost is $\sum_i\dim U_i$. Slice rank $\SR$ minimizes this cost. Normalize $T$ at the place in question, so it is integral with a unit entry or has Frobenius norm one. On $N$ copies put $r_v(N)$ equal to the least slice rank of an approximant $S$ with
\[
 \begin{cases}
 T^{\boxtimes N}-S\in\ell^{q_N}\mathbb Z_\ell^{\prod_i d_i^N},
     &q_N\ge1,\ q_N/N\to a,\quad v=\ell,\\
 \|T^{\boxtimes N}-S\|_2\le\delta_N,
     &0<\delta_N<1,\ -N^{-1}\log\delta_N\to a,\quad v=\infty .
 \end{cases}
\]
In both cases $0\le a<\infty$. At a finite place the $q_N$ are
integers, ranks are over $\mathbb Q_\ell$, and individual slice
factors may have denominators. At infinity we further assume
$-\log(1-\delta_N^2)=o(N)$. This matters only at $a=0$, where
it allows any fixed error in $(0,1)$ and even errors tending to one
provided that $1-\delta_N^2$ decays subexponentially.
\begin{theorem}[Precision curve]\label{thm:curve}
For every sequence satisfying the corresponding conditions above,
\[
 \lim_N N^{-1}\log r_v(N)
 =\inf_B\max_{P:\, C_B(P)\le a}\min_i H(P_i)
 =\max_{\Gamma_v(T,p)\le a}\min_i H(p_i).
\]
\end{theorem}

\subsection{From the precision curve to entanglement}
Write $F_v(a)$ for the exponent in Theorem~\ref{thm:curve} and
$b_v(s)=\inf\{a\ge0:F_v(a)\ge s\}$, with $\inf\varnothing=+\infty$. For a unit complex tensor $T$, let $E_{t,\theta}$ be Vrana's logarithmic spectral functional \cite{Vrana} with $t=\alpha/(1-\alpha)>0$ and weights $\theta$ on the individual legs. The connection between the two parts of the paper is
\[
             F_\infty(a)=\inf_{\theta,\,t>0}
                        \{E_{t,\theta}(T)+2ta\},
\]
where $\theta$ ranges over the entire probability simplex. Thus entanglement measurements determine the cost of approximating tensor powers, even when a slice decomposition may use arbitrary bases mixing the copies. Conversely, divisibility at finite places gives a lower bound on the unnormalized entanglement functional itself (Corollary~\ref{cor:arithmetic}). We prove the general dual formula in Section~\ref{sec:local} and identify its complex objective in Section~\ref{sec:bv}.

\subsection{Context and proof strategy}
Weighted slice rank connects asymptotic rank bounds with the
geometry of marginal spectra~\cite{CLZ}. Barez~\cite{Barez} gives the asymptotic slice rank over a field, including positive characteristic. His Theorem~B identifies the zero-budget residue rate. We prove
this endpoint directly in Section~\ref{sec:local}. Positive budgets require information about entries that vanish on reduction. We scale before reducing, keeping track of the induced flags. A version of the Steinberg lifting argument in \cite{Barez} applied to a tensor with exterior-power factors produces determinants of several heights. These determinants force large dimensions for permutation-invariant covering subspaces even after the precision cutoff.

At infinity the obstruction comes from typical subspaces of a scaled pure state. The same scaling gives an optimal orthogonal measurement for the positive-price functional of Bug\'ar and Vrana \cite[Theorems~3.13 and 4.6]{BV}. Their results cover the regularized formula and single-copy equality for free support. We use the ordering of the scaled marginal probabilities a second time to control arbitrary contractions, via triangularization and a one-dimensional small-interval estimate. At zero price the relevant objects are the quantum functionals of Christandl, Vrana and Zuiddam \cite{CVZ}, identified with the upper support functionals in \cite{SDW}. For related optimization methods on moment polytopes see \cite{DSW}.

The adelic comparison in \cite{ATG} studies local prices for tensors with geometric placements. Our comparison uses a specified marginal majorization bound in place of a chosen geometric functional. It gives an explicit inequality between the precision budgets required to force a given slice exponent, with equality on integer diagonals at full entropy (Section~\ref{sec:examples}). Our height argument uses the rectangular lattice estimate of Chen and Yuan \cite{CY} to measure a single integer pairing at all places.

\paragraph{Guide to the proofs.}
Section~\ref{sec:duality} constructs local scalings at a prescribed marginal target. Section~\ref{sec:flags} constructs the determinant tests needed at finite places. Section~\ref{sec:local} combines the two local arguments to prove the precision curve and the product law. Sections~\ref{sec:height} and~\ref{sec:examples} give the height comparison and its applications, including the group threshold and the complete curve for $S_3$ at $2$. Section~\ref{sec:bv} proves the measurement formula and analyzes the loss under local contractions.

\input{duality}
\input{flags}
\input{local}
\input{height}
\input{applications}
\input{measurement}
\input{loss}
\section{Open questions}
The budget inequality~\eqref{eq:budget} compares independent local
optimizations. When can a single rational approximant of controlled
height realize prescribed accuracies at several places? Even the
addition tensors in Section~\ref{sec:prime} give a concrete test
case.

At a finite place, quantifier elimination gives a rational
polyhedron for the epigraph of $\Gamma_\ell$. Can one compute its
supporting inequalities directly from the group algebra for a
multiplication tensor? Theorem~\ref{thm:semidirect} computes one
precision curve without constructing the entire polyhedron.

At infinity, does $\Delta_N/\log N$ converge whenever the active
covariance rank exceeds one? Theorem~\ref{thm:readable-loss} shows
how much of the logarithmic loss is forced by the legs that
individually determine the weighted surprisal. What additional
constraints arise when several legs are needed to determine it?

\section*{Use of AI tools}
The authors used ChatGPT, Kimi, and Step as auxiliary tools during the development and preparation of this work, including for exploratory discussions, mathematical reasoning, literature-related assistance, computational checks, and manuscript preparation.

\begingroup
\small\raggedright

\input{references}
\endgroup
\end{document}

%% file: duality.tex
\section{Local duality and regular witnesses}
\label{sec:duality}

We use natural logarithms. At a finite place let
$K=\overline{\mathbb Q}_{\ell}$, with valuation ring $\mathcal O$ and
$v(\ell)=1$. At the infinite place work over $\mathbb C$. The allowed
changes of basis $B=\bigotimes_i B_i$ are integral invertibles at a
finite place and unitaries at infinity. All probability laws below are
supported on the nonzero coefficients of the tensor in the indicated
basis. In particular, the relative entropy at infinity uses the
possibly unnormalized measure $|BT|^2$.

\subsection{Potentials and ordered marginals}

Write $u=(u_i)_{i=1}^k$, where $u_i\in\mathbb R^{d_i}$, and put
$u(e)=\sum_i u_i(e_i)$. Call $(B,u)$ feasible if
\[
 \begin{cases}
 u(e)\le v((BT)_e) \quad\text{for every supported }e,
     & v\mid\ell,\\[2mm]
 \displaystyle
 \left\|\left(\bigotimes_i\operatorname{diag}(e^{u_i})\right)BT
       \right\|_2\le1,
     & v=\infty.
 \end{cases}
\]
By permuting rows we may arrange that every $u_i$ is increasing, with
ties allowed. Write
\[
 s_{ij}(u)=\sum_{a=1}^j u_i(a),\qquad
 \mathcal Q_v(T)=
 \overline{\{x:\ x_{ij}\le s_{ij}(u)
       \text{ for some feasible }(B,u)
       \text{ with increasing }u_i\}}.
\]
For a decreasing probability vector $p_i$ put $p_i(d_i+1)=0$.

\begin{proposition}[Local duality]
The set $\mathcal Q_v(T)$ is convex. At a finite place it is a
rational polyhedron. For every tuple of shapes $p$,
\begin{equation}
 \begin{split}
 \Gamma_v(T,p)
 &=\sup_{\substack{(B,u)\ \mathrm{feasible}\\u_i\ \mathrm{increasing}}}
       \sum_i\langle p_i,u_i\rangle\\
 &=\sup_{x\in\mathcal Q_v(T)}
       \sum_{i=1}^k\sum_{j=1}^{d_i}
           (p_i(j)-p_i(j+1))x_{ij}.
 \end{split}
 \label{eq:local-potential}
\end{equation}
The equality includes the value $+\infty$.
\end{proposition}

\begin{proof}
Fix a basis $B$. Write $K_i(p_i)$ for the convex hull of the
permutations of $p_i$. By the characterization of majorization by
doubly stochastic matrices, the marginal restrictions are
$P_i\in K_i(p_i)$. Introduce independent variables $x_i\in K_i(p_i)$
and dualize the equalities $x_i=P_i$. Convex minimax gives
\[
 \min_{P_i\preceq p_i} C_B(P)
 =\sup_u\left\{
   \sum_i\min_{x_i\in K_i(p_i)}\langle x_i,u_i\rangle
   +\min_P\bigl(C_B(P)-E_Pu\bigr)\right\}.
\]
Here and below we use Sion's minimax theorem \cite[Corollary~3.3]{Sion} in the following
form. If $X$ is compact convex, $Y$ is convex, and a real-valued
function on $X\times Y$ is continuous and convex in its first
variable and continuous and concave in its second, then
\[
 \min_{x\in X}\sup_{y\in Y}F(x,y)
 =\sup_{y\in Y}\min_{x\in X}F(x,y).
\]
The common value may be $+\infty$. In the present application $X$
is the product of the supported probability simplex and the
polytopes $K_i(p_i)$, while $Y=\prod_i\mathbb R^{d_i}$.
The Lagrangian
\[
 C_B(P)+\sum_i\langle x_i-P_i,u_i\rangle
\]
has the stated properties. Its supremum over the multipliers is
$C_B(P)$ when all equalities hold and $+\infty$ otherwise.
Thus the formula also covers infeasible marginal constraints.

At a finite place the last minimum equals
$\min_e(v((BT)_e)-u(e))$. At infinity the Gibbs variational identity
gives
\[
 -\frac12\log\sum_e |(BT)_e|^2 e^{2u(e)}.
\]
In either case adding this minimum to every coordinate of one
potential makes the new minimum zero and leaves the dual expression
unchanged. Allowing all feasible potentials therefore gives the same
supremum. The rearrangement inequality pairs decreasing $p_i$ with
increasing $u_i$. Taking the supremum over $B$ and summing by parts
proves \eqref{eq:local-potential}. The coefficients of the prefixes
are nonnegative, so downward closure and passage to the closure do
not affect the answer.

At a finite place it suffices to use rational potentials. For each
fixed basis the feasibility and ordering inequalities are rational
linear inequalities. Equivalently, consider full lattices
$\Lambda_i=M_i\mathcal O^{d_i}$ satisfying
\[
                   T\in\bigotimes_i\Lambda_i.
\]
The increasing elementary-divisor valuations of $M_i$ are exactly
the feasible potential lists. This follows by writing $M_i$ as an
integral invertible matrix times a diagonal matrix times an integral
invertible matrix. The sum of the first $j$ valuations is the minimum
valuation of a $j$-rowed minor of $M_i$.

Given two lattice tuples, on each leg choose a common frame in which
both lattices are diagonal, by elementary divisors on the transition
matrix. All the data lie in a finite extension after adjoining the
finitely many required entries. Interpolate the diagonal valuations
linearly in this frame at rational parameters, enlarging the field
if necessary. Membership of $T$ persists since in the common frame
it is expressed by linear inequalities on the valuations. Each
minor of a generator matrix in the original coordinates is a fixed
minor of the frame multiplied by the product of the corresponding
column scalars. Its valuation is affine along the interpolation, or
identically infinite. The minimum over minors is concave. Thus each
interpolated prefix dominates the interpolation of the two original
prefixes. Downward closure and limits prove convexity.

For rational polyhedrality introduce nonzero field variables
$y_{ij}$ and require every $j$-rowed minor of $M_i$ to have
valuation at least $v(y_{ij})$. Together with invertibility and
the membership condition
\[
 (\bigotimes_i M_i^{-1})T\in\mathcal O^{\prod_i d_i},
\]
these are first-order conditions in the language of valued fields.
One may introduce inverse matrices as additional variables.
After existentially quantifying the matrix variables, Robinson's
quantifier elimination theorem \cite[Theorem~4.4]{Marker} gives a
quantifier-free formula in the $y_{ij}$ with parameters in $K$.
Its truth depends only on their valuations, by the original
description.

Write $y=(y_1,\ldots,y_n)$ and fix
$q\in\mathbb Q^n$. Choose $a_j\in K^\times$ with $v(a_j)=q_j$.
Only finitely many polynomials occur in the quantifier-free
formula. Discard identically zero polynomials after evaluating
their occurrences with $v(0)=+\infty$. For each remaining
polynomial $F=\sum_\alpha c_\alpha y^\alpha$, with like terms
collected, put
\[
 t_F=\min_{\alpha:c_\alpha\ne0}
       \{v(c_\alpha)+\alpha\cdot q\}.
\]
Choose $b_F\in K^\times$ of valuation $t_F$. The polynomial
$b_F^{-1}F(a_1Z_1,\ldots,a_nZ_n)$ has integral coefficients
and nonzero reduction, since at least one coefficient is a unit
and the monomials are distinct. The product of these reductions
and $Z_1\cdots Z_n$ is a nonzero polynomial over the infinite
residue field. Choose a point where this product does not vanish
and lift its coordinates to units $z_j$. Then simultaneously
for all the polynomials in question,
\[
                    v(F(a_1z_1,\ldots,a_nz_n))=t_F .
\]
Since the truth of the formula is constant on the valuation
fiber, this single choice decides membership for $q$.

Each $t_F$ is the minimum of finitely many rational affine
functions of $q$. Subdividing according to the minimizing
monomials and the resulting comparisons gives a finite union of
rational linear cells, allowing strict inequalities. The real
closure of each nonempty rational cell is a rational polyhedron,
by density of rational points in rational relatively open
polyhedra. Rational feasible prefixes are dense in the defining
downward hull by rational approximation in each fixed-basis
feasibility polyhedron. Hence $\mathcal Q_v(T)$ is a finite union
of rational polyhedra. As it is closed and convex, it equals their
closed convex hull, which is a rational polyhedron by the finite
generator and recession ray description.

At infinity use arbitrary invertible matrices $g_i$ with
$\|(\bigotimes_i g_i)T\|_2\le1$. Singular value decomposition identifies
the feasible lists with their increasing log singular values.
Between two choices take paths $g_i(s)=e^{sX_i}g_i(0)$,
$0\le s\le1$, with $X_i$ Hermitian. Polar decomposition realizes the
desired endpoint up to left unitaries. The log tensor norm is convex
along the path, as is seen by expanding in eigenbases of the $X_i$.
The sum of the $j$ smallest log singular values is
\[
             -\log\left\|\bigwedge\nolimits^j g_i(s)^{-1}
                        \right\|_{\mathrm{op}}.
\]
This is concave by the three-lines theorem applied to matrix
coefficients of $\bigwedge^j(g_i(0)^{-1}e^{-zX_i})$. On each vertical
line the imaginary right factor is unitary. Hence feasibility persists
and each prefix dominates its affine interpolation, as required.
\end{proof}

In particular, at a finite place the epigraph of $\Gamma_v$ on the
ordered probability simplices is rational polyhedral. In the
generator description of $\mathcal Q_v(T)$, the point generators
give linear lower bounds on the cost, and the recession directions
give linear restrictions on its finite domain.

\subsection{A common shape for entropy constraints}

\begin{corollary}
For either kind of place,
\[
 (h,c)\in\mathcal R_v(T)
 \quad\Longleftrightarrow\quad
 \exists\,p:\quad H(p_i)\ge h_i\ \ (1\le i\le k),
                 \qquad \Gamma_v(T,p)\le c.
\]
\end{corollary}

\begin{proof}
If some $h_i>\log d_i$ both conditions fail. Otherwise repeat the
fixed-basis duality argument with the compact convex marginal sets
$\{x_i:H(x_i)\ge h_i\}$. Let $D_h$ be their product intersected with
the decreasing chambers. Rearrangement gives
\[
 \sup_B\min_{P:\ H(P_i)\ge h_i} C_B(P)
 =\sup_{x\in\mathcal Q_v(T)}\min_{p\in D_h}
       \sum_{i,j}(p_i(j)-p_i(j+1))x_{ij}.
\]
The inner minimum is continuous in $x$ by compactness and
nondecreasing in every prefix. This justifies using the closed
downward hull. The set $D_h$ is nonempty, compact and convex, since each entropy
superlevel set is closed and convex and contains the uniform law.
The displayed pairing is continuous and bilinear in $(p,x)$.
Sion's theorem therefore applies with compact minimizing set $D_h$
and convex maximizing set $\mathcal Q_v(T)$, without any boundedness
assumption on the latter. By \eqref{eq:local-potential} the result is
$\min_{p\in D_h}\Gamma_v(T,p)$. This minimum is attained since
$\Gamma_v(T,\cdot)$ is a supremum of continuous linear functions
and hence lower semicontinuous.
\end{proof}

\subsection{Regularization and attainment}

Suppose $\Gamma_v(T,p)<\infty$. We can compress each leg to its
flattening image. Use an orthonormal frame at infinity and a frame
of the saturated image lattice at a finite place. If the resulting
dimension is $r_i$, finiteness forces $p_i(j)=0$ for $j>r_i$, by
choosing a basis supported on the first $r_i$ letters. Delete those
trailing zeros. At a finite place, after any ambient integral basis
change, the inclusion frame has an $r_i$-rowed unit minor. Restricting
to these rows gives an integral invertible change on the compressed
space. A law there extends by zeros with the same cost and
majorization constraints. Conversely extend compressed bases by
unused coordinates. At infinity restriction of a scaling to the
active subspace increases the ordered smallest singular values by
interlacing of the squared singular values. The reverse inequality
follows by extending a compressed scaling with sufficiently large
singular values on the unused directions. Thus compression preserves
the cost. We use the compressed dimensions below.

For $\epsilon>0$ define on each probability simplex
\[
 f_i(x)=-\epsilon^{-1}\operatorname{dist}_2(x,K_i(p_i))^2
                        +\epsilon H(x),\qquad
 V_\epsilon=\inf_B\max_P\left\{\sum_i f_i(P_i)-C_B(P)\right\}.
\]
These utilities are continuous, symmetric and strictly concave.
Squared distance to a closed convex set is continuously
differentiable, with gradient twice the difference from the nearest
point. In particular its gradient is bounded on the simplex.
Testing laws admissible for $p$ shows
$V_\epsilon\ge-\Gamma_v(T,p)$.

At infinity the basis minimum is attained. The inner maximum is
lower semicontinuous since any law supported at a limiting basis
remains supported along a convergent sequence eventually, and its
cost converges. At a finite place we give the extension argument
explicitly, since real optimal potentials need not belong to the
original value group.

Fix a nonprincipal ultrafilter $\mathcal U$ on $\mathbb N$ and
let $K^*$ be the corresponding ultrapower of $K$, with valuation
$v^*$ and value group ${}^*\mathbb Q$. Put
\[
 \begin{split}
 R&=\{x\in K^*:v^*(x)\ge -n
                    \text{ for some }n\in\mathbb N\},\\
 I&=\{x\in K^*:v^*(x)>n
                    \text{ for every }n\in\mathbb N\}.
 \end{split}
\]
Here $v^*(0)=+\infty$. The ring $R$ is a valuation ring with
maximal ideal $I$, corresponding to coarsening by the convex
subgroup of bounded elements of ${}^*\mathbb Q$. Its residue
field $L=R/I$ is algebraically closed. Indeed $K^*$ is
algebraically closed by the ultrapower theorem, and a monic
polynomial over $L$ lifts to a monic polynomial over $R$ whose
roots in $K^*$ all belong to $R$, since a valuation ring is
integrally closed.

For $x\in R\setminus I$ define
\[
             w(\bar x)=\operatorname{st}(v^*(x)).
\]
The valuation $v^*(x)$ is bounded, and changing the representative
by an element of $I$ leaves it unchanged. The valuation identities
and inequality descend under standard part, giving a valuation
on $L$ extending that on the diagonally embedded $K$. Its value
group is $\mathbb R$, since every real number is a limit of
rational valuations. In particular $(K,v)\subseteq(L,w)$ is an
extension of nontrivially valued algebraically closed fields.
We continue to write $v$ for $w$.

Write $F(P)=\sum_i f_i(P_i)$ and let
$a=\min_e v(T_e)$. For any integral invertible basis tuple over
either field all entry valuations are at least $a$, with minimum
exactly $a$, by applying the tuple and its inverse. For a vector
of entry costs $c\in[a,+\infty]^E$ with minimum $a$, where $E$
is the product alphabet, set
\[
 J(c)=\max_{P:\,P(e)=0\ {\rm if}\ c_e=+\infty}
       \left\{F(P)-\sum_{e:c_e<+\infty}P(e)c_e\right\}.
\]
We claim that $J$ is continuous for coordinatewise convergence
in the extended interval. For the lower bound test a maximizing
law for the limit, whose support has finite limiting costs.
For the upper bound pass to a convergent subsequence of maximizing
laws along a subsequence realizing the upper limit. Their expected
costs are uniformly bounded above, since $F$ is bounded and a
point mass of cost $a$ is always available. Thus the limiting law
assigns zero mass to every entry of infinite limiting cost.
Applying lower semicontinuity to the nonnegative excess costs
$c_e-a$ gives
\[
 \liminf_n\sum_e P_n(e)(c_{n,e}-a)
 \ge \sum_{e:c_e<+\infty}P(e)(c_e-a),
\]
with zero mass contributing zero. Continuity of $F$ proves the
upper bound. The same conclusion holds for ultralimits by
compactness of the extended cost interval and the simplex.

Take a minimizing sequence of basis tuples over $K$. Their
ultrapower entries belong to $R$, and their images in $L$ form
integral invertible matrices because the determinants have
valuation zero. Polynomial evaluation commutes with passage to
$R/I$. Consequently the entry costs of the resulting tuple are
the coordinatewise ultralimits of the original costs, with
positive infinite valuation giving a zero coefficient. By the
continuity just proved its objective is $V_\epsilon$.

Finally let $B'$ be any integral invertible tuple over $L$.
For each $n$ enclose each finite entry cost of $B'T$ in an open
interval with rational endpoints of length less than $1/n$,
and require each infinite entry cost to exceed $n$. Together
with integrality and valuation-zero determinants these are
finitely many existential valued-field conditions over $K$:
rational bounds are represented by elements of $K^\times$ of
the prescribed valuations. They hold in $L$, and hence in $K$
by quantifier elimination \cite[Theorem~4.4]{Marker}. The
resulting tuples over $K$ have entry costs converging
coordinatewise to those of $B'T$. Continuity of $J$ therefore
gives $J(c(B'))\ge V_\epsilon$. Thus the constructed tuple
attains the minimum even among all integral invertible tuples
over $L$.

At an attaining basis choose a maximizing law $P$ and put $m_i=P_i$.
The marginals are unique by strict concavity. Every letter occurs
in the support by full flattening rank. Mixing in a point mass using
a missing letter would gain order $-\delta\log\delta$ in entropy at
mixing proportion $\delta$, against bounded first-order losses.
The relative entropy term at infinity can only improve this estimate
at a missing supported entry. Thus every $m_i$ is positive. Moreover
\begin{equation}
 C_B(P)+\epsilon^{-1}\sum_i
      \operatorname{dist}_2(m_i,K_i(p_i))^2
 \le \Gamma_v(T,p)+\epsilon\sum_i\log d_i .
 \label{eq:regular-budget}
\end{equation}
The costs have a basis-independent lower bound, namely the minimum
entry valuation at a finite place and $-\log\|T\|_2$ at infinity.

\begin{lemma}[Regular local witnesses]
\label{lem:regular}
For every finite-cost target $p$ and every $\eta>0$, after the
compression above there are positive decreasing probability vectors
$m_i$, increasing real potentials $u_i$ and a basis $B$ such that
\[
 \operatorname{dist}_2(m_i,K_i(p_i))<\eta,\qquad
 \sum_i\langle m_i,u_i\rangle=C_B(P)\le\Gamma_v(T,p)+\eta
\]
for a supported law $P$ with marginals $m_i$. The pairs $m_i,u_i$
have exactly the same ties.
\begin{enumerate}
\item At a finite place the data may be taken over $L$. Choose
$D_i=\operatorname{diag}(s_{ij})$ with $v(s_{ij})=u_i(j)$.
Then $Y=(\bigotimes_iD_i^{-1})BT$ is integral, and its reduction
$A$ admits marginals $m_i$ on its support after every product of
invertible block lower triangular changes preserving the tails of
large $u_i$, with blocks given by equal potentials.
\item At infinity $M=(\bigotimes_i\operatorname{diag}(e^{u_i}))BT$
has norm one, $P=|M|^2$, and its one-leg density matrices are
$\operatorname{diag}(m_i)$ in the indicated output bases.
\end{enumerate}
\end{lemma}

\begin{proof}
Use the preceding optimizer with $\epsilon$ sufficiently small in
\eqref{eq:regular-budget}. Take $u_i=\nabla f_i(m_i)$ up to additive
constants. Symmetry gives equal derivatives on equal coordinates.
Strict concavity applied to the transposition of two unequal
coordinates gives strictly opposite ordering of their derivatives.
Permute the basis letters accordingly.

At a finite place first variation toward point masses shows that
$u(e)-v((BT)_e)$ is maximized on every entry used by $P$. Shift one
potential to make this maximum zero. This proves feasibility, the
mean-cost identity and integrality of $Y$. For any feasible potentials
the sum
\[
       \sum_i\max_x\{f_i(x)-\langle x,u_i\rangle\}
\]
bounds the fixed-basis maximum from above. Equality holds here, with
unique maximizing vectors $m_i$, so the gradient of this bound in
the potentials is $(-m_i)_i$.

Lift any indicated residue changes to integral block lower triangular
matrices $C_i$ with invertible diagonal blocks. Replace $B_i$ by
$D_iC_iD_i^{-1}B_i$. These changes are integral invertible by the
ordering of the potentials. The same potentials are feasible, and
the tight entries are exactly the transformed residue support.
If this support does not admit $m$, strict separation from its
marginal polytope gives vectors $b_i$ with
$\sum_i b_i(e_i)\le0$ on all tight entries and
$\sum_i\langle m_i,b_i\rangle>0$, after a constant shift.
A sufficiently small positive perturbation $u_i+\delta b_i$
preserves every inequality and strictly decreases the dual bound,
contradicting minimality over $L$. Indeed the finitely many nontight supported entries have strictly
positive slack, while the tight inequalities are preserved by
the choice of $b$. The directional derivative of the dual bound
is $-\sum_i\langle m_i,b_i\rangle<0$, by uniqueness of the
maximizing marginal vectors. No ordering constraint is needed
for this dual bound.

At infinity the maximizing law is positive on the entire support
by the entropy term in negative divergence. First variation gives
$P(e)=|(BT)_e|^2e^{2u(e)}$ after normalization by additive constants.
This gives the norm and mean-cost identities. For invertible local
matrices $g_i$ let $x_i(g)$ be their log singular values. The function
\[
 \log\|(\bigotimes_i g_i)T\|_2+
       \sum_i\max_x\{f_i(x)-\langle x,x_i(g)\rangle\}
\]
bounds $V_\epsilon$ from above by singular value decomposition and
the Gibbs variational formula. Equality holds at
$g_i=\operatorname{diag}(e^{u_i})B_i$. Vary one such matrix by
$e^{sX}g_i$ for arbitrary Hermitian $X$. The derivative of the first
term is $\operatorname{Tr}(X\sigma_i)$, where $\sigma_i$ is the
corresponding density matrix of $M$. The derivative of the spectral
term is $-\operatorname{Tr}(X\operatorname{diag}(m_i))$. Indeed its
gradient in the log singular values is $-m_i$ by uniqueness of the
maximizer. Within a tied singular space the first-order changes of
the log singular values are the eigenvalues of the compression of
$X$, by perturbing $g_i g_i^*$; their common multiplier uses only
their sum. Stationarity for every $X$ proves the asserted diagonal
density matrices.
\end{proof}

%% file: flags.tex
\section{Residual flags and permutation-invariant slice covers}
\label{sec:flags}

This section converts a prescribed-marginal condition on a residual
tensor into a lower bound against slice decompositions in arbitrary
bases of its grouped powers. The argument works over an algebraically
closed field of arbitrary characteristic. We use the bounded-auxiliary
lifting argument of Barez~\cite[Section~2]{Barez}, with exterior powers
encoding the prescribed marginals.

Let \(K\) be an algebraically closed field, let \(k\geq 2\), and put
\(V_i=K^{d_i}\), with ordered basis \(e_{i1},\ldots,e_{i,d_i}\).
Fix a nonzero tensor \(A\in\bigotimes_{i=1}^k V_i\) and strictly
positive probability vectors
\[
 m_i(1)\geq m_i(2)\geq\cdots\geq m_i(d_i)>0.
\]
For each \(i\), consider the flag consisting of the tail spaces
\[
 E_{ij}=\operatorname{span}\{e_{ij},\ldots,e_{i,d_i}\},
 \qquad 2\leq j\leq d_i,\qquad m_i(j-1)>m_i(j).
\]
We say that \(A\) is \emph{balanced along these flags} if, for every
tuple of invertible maps \(C_i\) preserving the indicated spaces, the
support of \((\bigotimes_i C_i)A\) carries a probability distribution
\(P\) with \(P_i=m_i\) for all \(i\). In particular, arbitrary changes
of basis inside a block of equal probabilities are allowed.

A prefix minor of height \(r\) on \(r\) vector slots of \(V_i\) is the
multilinear form
\[
 (v_1,\ldots,v_r)\longmapsto
 \det\bigl(e_{ia}^{*}(v_b)\bigr)_{1\leq a,b\leq r}.
\]
Products of minors below always use disjoint sets of slots. We write \(A^{\boxtimes N}\) for the grouped power in
\(\bigotimes_i V_i^{\otimes N}\). The symmetric group \(S_N\) acts on
each grouped leg by permuting its \(N\) positions.

\begin{lemma}[Prefix-minor certificates]
\label{lem:flags}
Suppose that \(A\) is balanced along the flags associated with \(m\).
For every sufficiently large \(N\) there exist multilinear forms
\(L_i\) on \(V_i^{\otimes N}\) such that
\[
              (\bigotimes_i L_i)(A^{\boxtimes N})\neq 0.
\]
Each \(L_i\) is a product of prefix minors and coordinate forms on
\(O(1)\) exceptional positions. Every coordinate word on which \(L_i\)
is nonzero contains letter \(j\) exactly \(Nm_i(j)+O(1)\) times.
Moreover, if \(U_i\subseteq V_i^{\otimes N}\) is \(S_N\)-invariant and
\(L_i|_{U_i}\neq 0\), then
\[
             \dim U_i\geq
             \exp\bigl(NH(m_i)-O(\log(N+1))\bigr).
\]
The constants may depend on \(A,m\) and the dimensions, but are
independent of \(N\) and \(U_i\).
\end{lemma}

\begin{proof}
We first assume that all the probabilities are rational and choose a
positive integer \(D\) clearing their denominators. Write
\(G=\prod_i\mathrm{SL}(V_i)\). In a finite-dimensional rational
representation \(W\) of \(G\), consider the vector
\[
 X=A^{\otimes D}\otimes
 \bigotimes_i\bigotimes_{j=2}^{d_i}
 \left(e_{ij}\wedge\cdots\wedge e_{i,d_i}\right)^{
        \otimes D(m_i(j-1)-m_i(j))}.
\]
Each group factor acts diagonally on all its natural and exterior
power factors.

\medskip
\noindent\emph{Semistability of the decorated vector.}
We verify the Hilbert--Mumford criterion~\cite{GIT}. Take an arbitrary
one-parameter subgroup of \(G\), with its descending weight filtration
on each leg. Split this filtration and the prescribed tail flag in a
common basis, ordered so that the indicated tails are coordinate
tails. Such a basis exists for any two flags, by successively lifting
bases of the quotients of their pairwise intersections by the sums of
the two adjacent smaller intersections.

Let \(a_{ij}\) be the filtration weights of this common basis. Their
sum on each leg is zero. The minimum weight of a tensor can be read
in any basis splitting its filtration, since membership in a
filtration step is intrinsic. The same observation applies to the
induced tensor and exterior power filtrations. In the common basis
the support of \(A\) admits the prescribed marginals, so its minimum
weight is at most \(\sum_{i,j}m_i(j)a_{ij}\). Each displayed exterior
vector is a volume element of its tail and hence a nonzero scalar
multiple of the corresponding wedge in the common basis. The
decorations contribute exactly \(D(m_i(1)-m_i(j))\) occurrences of
letter \(j\) on leg \(i\). Consequently the minimum weight of \(X\)
is at most
\[
 D\sum_{i,j}m_i(j)a_{ij}
 +D\sum_{i,j}(m_i(1)-m_i(j))a_{ij}
 =D\sum_i m_i(1)\sum_j a_{ij}=0.
\]
Thus \(X\) is semistable.

\medskip
\noindent\emph{A bounded number of auxiliary positions.}
We recall the lifting step in the proof of
\cite[Lemma~2.1]{Barez}. This step applies to any finite-dimensional
rational \(G\)-module \(W\). Choose a homogeneous invariant polynomial
\(f\) of degree \(l>0\) with \(f(X)\neq 0\). Set
\[
 E=W^{\otimes l},\qquad D_0=E^{S_l},\qquad Q=E/D_0.
\]
The identification \(D_0^*=\operatorname{Sym}^l(W^*)\) gives an
equivariant functional on \(D_0\) taking \(x^{\otimes l}\) to \(f(x)\).
This identification uses the duality between invariants and
coinvariants and involves no division by \(l!\).

We claim that there is a fixed nonzero finite-dimensional
rational $G$-module $M$ and a $G$-map
\[
 \Phi:E\otimes M\longrightarrow M,\qquad
 \Phi|_{D_0\otimes M}=f\otimes\operatorname{id}_M.
\]
In characteristic zero this follows from complete reducibility
with $M=K$.

Suppose that $\operatorname{char}K=p>0$. Choose a Borel subgroup
$B$ with the convention that
$\nabla(\mu)=\operatorname{ind}_B^G K_\mu$ for dominant $\mu$,
and write $\Delta(\mu)$ for the Weyl module.
Let $\rho$ be the half-sum of the positive roots. We use the
standard Steinberg module and induction results of
\cite[Part II, Sections 2--4]{Jantzen}, taking the trivial module
on any trivial factor.
Choose $r$ sufficiently large that
for $\lambda=(p^r-1)\rho$ the weight $\lambda+\nu$ is dominant for every weight $\nu$ of $Q^*$.
This is possible since $Q^*$ has finitely many weights and
$\langle\rho,\alpha^\vee\rangle=1$ for every simple root.
Put
\[
 M=\operatorname{St}_r
   \cong\nabla(\lambda)\cong\Delta(\lambda).
\]

By the tensor identity,
\[
 Q^*\otimes M
 \cong\operatorname{ind}_B^G
       ((Q^*|_B)\otimes K_\lambda).
\]
By triangularization the module inside the induction functor
has a filtration with one-dimensional quotients
$K_{\lambda+\nu}$, with multiplicities.
Kempf vanishing gives
$R^j\operatorname{ind}_B^G K_{\lambda+\nu}=0$ for $j>0$.
The long exact sequences, applied successively along the
filtration, therefore give a filtration of $Q^*\otimes M$
with quotients $\nabla(\lambda+\nu)$.
The Weyl--induced vanishing theorem
\cite[II.4.13]{Jantzen} now gives
\[
 \operatorname{Ext}^1_G(M,Q^*\otimes M)=0.
\]
Here all Ext groups are taken in the category of rational
$G$-modules.

Apply $\operatorname{Hom}_G(M,-)$ to
\[
 0\longrightarrow Q^*\otimes M
 \longrightarrow E^*\otimes M
 \longrightarrow D_0^*\otimes M\longrightarrow0.
\]
The map $a\mapsto f\otimes a$ lifts to a $G$-map
$M\to E^*\otimes M$. Tensor--Hom adjunction gives the
claimed $\Phi$.

Iterating $\Phi$ on $h$ blocks gives a $G$-map
$E^{\otimes h}\otimes M\to M$ whose value on
$X^{\otimes lh}\otimes a$ is $f(X)^h a$.
Choose $a\in M$ and $\beta\in M^*$ with $\beta(a)=1$.
Pairing the output with the last factor of $M\otimes M^*$
gives an invariant form nonzero on
$X^{\otimes lh}\otimes a\otimes\beta$.
This uses no division by $\dim M$.

In positive characteristic, on the factor $\mathrm{SL}(V_i)$ put
$s=p^r-1$. Multiplication of sections gives a nonzero map
\[
 \bigotimes_{j=1}^{d_i-1}
       (\bigwedge^j V_i)^{\otimes s}
       \longrightarrow \nabla(s\rho_i).
\]
Indeed the fundamental induced modules are the exterior
powers, and a product of nonzero sections on the integral
flag variety is nonzero. The target is simple, so the map
is surjective. Composing with the exterior quotient maps
realizes the Steinberg module as a quotient of
$V_i^{\otimes s\binom{d_i}{2}}$.
The Steinberg module is self-dual, so the same holds for
its dual. Taking external products and pulling back the
invariant form thus requires exactly
\[
       a_i=2s\binom{d_i}{2}=s d_i(d_i-1)
\]
auxiliary natural slots on leg $i$, independently of $h$.
In characteristic zero take $a_i=0$.
Expanding preimages of $a$ and $\beta$ into pure tensors
and retaining a nonzero summand gives the required
auxiliary inputs.

\medskip
\noindent\emph{From exterior decorations to prefix minors.}
Put \(N=Dlh\). Fix all exterior factors to their displayed values,
leaving the \(N\) original and \(a_i\) auxiliary natural positions
free on each leg. Every lower unitriangular matrix fixes every tail
wedge, so the resulting multilinear form is invariant under the
product of the lower unitriangular groups. Let $c_{ij}$ count occurrences of letter $j$ among the
$N+a_i$ free natural slots, including the auxiliary slots.
Invariance under the determinant-one diagonal torus implies
that
\[
 c_{ij}+N(m_i(1)-m_i(j))=b_i
\]
is independent of $j$. Summing over $j$ gives
\[
 d_i b_i=N+a_i+N(d_i m_i(1)-1),
 \qquad
 c_{ij}=Nm_i(j)+a_i/d_i.
\]
The displayed auxiliary construction gives
$a_i/d_i=s(d_i-1)$ in positive characteristic.
No uniformity is asserted for the auxiliary slots alone.
In any nonzero term after fixing an auxiliary coordinate word with counts
$b_{ij}'$, the original slots have counts
\[
 Nm_i(j)+a_i/d_i-b_{ij}'=Nm_i(j)+O(1).
\]

We give a characteristic-free proof that a multilinear form on one
leg invariant under the lower unitriangular group and having fixed
letter counts is a linear combination of products of prefix minors.
Order words lexicographically, with letter one first. The least word
with nonzero coefficient is ballot, meaning that in every prefix the
number of occurrences of any letter is at least the number of
occurrences of the next letter.

Indeed, fix adjacent letters \(j,j+1\) and freeze all positions
outside this pair to their values in the least word. Among the
remaining positions write \(c_S\) for the coefficient with letter
\(j+1\) precisely on \(S\), where \(|S|=b\) is fixed. Invariance under
\(e_j\mapsto e_j+z e_{j+1}\), for every \(z\in K\), implies
\[
                 \sum_{\substack{S\supseteq B\\|S|=b}}c_S=0
                 \qquad (|B|<b).
\]
Here one compares coefficients of the polynomial in \(z\) over the
infinite field \(K\). Thus
\(\sum_S c_S P(\mathbf1_S)=0\) for every multilinear polynomial \(P\)
of degree less than \(b\). If a prefix of the least word contained
more \(j+1\)'s than \(j\)'s, take
\[
 P(x)=
 \prod_{\substack{a\text{ in the suffix}\\\text{letter }j+1}}x_a
 \prod_{\substack{a\text{ in the prefix}\\\text{letter }j}}(1-x_a).
\]
Its degree is less than \(b\). It equals one on the least word, and
every other word of the prescribed counts on which it is nonzero is
lexicographically smaller. This is a contradiction.

The ballot word determines a standard tableau by placing the position
indices of each letter in its row in increasing order. The product
of the prefix minors on the columns of this tableau has the given
least word with coefficient one. Subtracting a suitable multiple
eliminates that word and preserves the invariance and letter counts.
Iteration proves the assertion. For several legs the invariant
spaces tensor, since the groups act on separate factors.

Choose a product of minors with nonzero evaluation on the original
and auxiliary inputs. Expand the minors meeting auxiliary positions
into coordinate terms and choose a summand retaining nonvanishing.
On leg \(i\) this leaves at most \(a_i(d_i-1)\) exceptional original
positions. All other positions belong to complete prefix minors.
The resulting forms have the asserted counts and nonzero evaluation.

\medskip
\noindent\emph{Real probabilities and arbitrary lengths.}
There are only finitely many support patterns obtained by changes
preserving the prescribed tails. Intersect their rational marginal
polytopes with the probability simplices, the weak ordering
constraints and the equations identifying coordinates in each
equal-probability block of \(m_i\). The resulting rational polytope
contains \(m\). Write \(m=\sum_\nu b_\nu w^{(\nu)}\) as a convex
combination of finitely many rational points in this polytope.
Choose these rational points positive and sufficiently close to
\(m\) to retain all strict inequalities between distinct blocks.
This is possible by taking a small rational simplex around \(m\)
in the affine span of its minimal face. Thus the prescribed flags
are identical for all these points, and each satisfies balance.

For each such rational point the construction works on all positive
multiples of a fixed integer \(D_\nu\). Concatenate the tests at
lengths \(D_\nu\lfloor Nb_\nu/D_\nu\rfloor\), omitting zero lengths.
On the bounded number of remaining positions use a nonzero
coordinate of \(A\). The products still evaluate nontrivially,
and their letter counts are \(Nm_i(j)+O(1)\). Ordering all complete
columns by decreasing height gives a single Young diagram on each
leg.

\medskip
\noindent\emph{Dimension of the permutation span.}
Fix a leg and an invariant space \(U\) detected by its form.
Contract the exceptional positions by their coordinate forms and
project to the exact letter counts of the remaining minors. These
operations commute with permutations of the remaining positions.
Their image has dimension at most \(\dim U\), and the product of
the remaining minors is nonzero on this image.

Apply the unnormalized signed sum of permutations in each column
to a vector with nonzero evaluation. A word with repeated letters
in a column vanishes under this operation in every characteristic.
Among the remaining words the prescribed counts force each column
of height \(r\) to contain exactly \(1,\ldots,r\). Indeed letter one
must occur in every column, then letter two in every column of
height at least two, and so on. The resulting vector is a nonzero
scalar multiple of the product of the alternating column vectors
\[
 z_r=\sum_{\sigma\in S_r}\operatorname{sgn}(\sigma)
      e_{\sigma(1)}\otimes\cdots\otimes e_{\sigma(r)}.
\]
No factorial is inverted. As in \cite[Lemma~3.1]{Barez}, distribute
these columns along each standard tableau of the resulting shape
\(\lambda\). The least words record the row indices of the tableau
entries and are pairwise distinct. Hence the resulting vectors are
linearly independent. With \(N'=|\lambda|=N-O(1)\) and
\(\lambda_j=Nm_i(j)+O(1)\), the hook-length formula gives
\[
 \dim U\geq f^\lambda
 \geq \frac{N'!}{\prod_{j=1}^{d_i}(\lambda_j+d_i)!}
 \geq \exp\bigl(NH(m_i)-O(\log(N+1))\bigr).
\]
This proves the lemma.
\end{proof}

\begin{corollary}[Invariant slice obstruction]
\label{cor:flag-cover}
Under the hypotheses of Lemma~\ref{lem:flags}, restrict each grouped
leg to a permutation-invariant coordinate subspace containing the
coordinate support of \(L_i\). If the resulting tensor belongs to
the sum of the singleton slabs associated with subspaces \(R_i\) of
dimensions \(r_i\), then for some \(i\),
\[
                 r_i\geq k^{-1}
                 \exp\bigl(NH(m_i)-O(\log(N+1))\bigr).
\]
\end{corollary}

\begin{proof}
On each restricted leg consider descending filtrations with weights
in \([0,1]\) and trace \(r_i\), counting multiplicities. Require that
every supported tensor coordinate in adapted bases have total weight
at least one. This requirement is intrinsic, since it expresses
membership in the sum of tensor products of filtration steps whose
levels sum to at least one. The given cover supplies feasible
zero-one filtrations.

Minimize the sum of the squares of all weights, counted
with multiplicity. In any chosen bases the constraints are
linear inequalities in a bounded cube together with the
trace equalities. There are only finitely many possible
coordinate support patterns. For each realized pattern the
feasible weight set is compact, and hence a global minimum
exists.

We prove uniqueness as a tuple of weighted filtrations.
Given two minimizing tuples, choose on each leg a basis
simultaneously splitting their two flags. Explicitly, for
descending flags $F^a$ and $G^b$, choose complements of
\[
 (F^{a+1}\cap G^b)+(F^a\cap G^{b+1})
 \quad\text{in}\quad F^a\cap G^b
\]
at every pair of steps, with zero terminal steps.
Descending induction shows that bases of these complements
together form a common splitting basis.

In these bases let $x$ and $y$ be the two weight arrays.
Both satisfy the same support inequalities because the
tensor filtration condition is intrinsic. Their midpoint
is feasible and has squared norm
\[
 \left\|\frac{x+y}{2}\right\|^2
 =\frac{\|x\|^2+\|y\|^2}{2}
   -\frac{\|x-y\|^2}{4}.
\]
Minimality implies $x=y$, so the weighted filtrations
coincide. Every tuple of invertible leg maps preserving
the tensor transports a minimizer to a minimizer, preserving
the individual traces and the objective. Uniqueness
therefore makes every filtration step invariant under
the corresponding leg action.
In particular the filtrations are invariant under simultaneous
permutation of the $N$ copies, as in \cite[Section~3]{Barez}.

The spaces \(U_i\) of weights at least \(1/k\) therefore form an
invariant slice cover with \(\dim U_i\leq kr_i\). The product test
is still nonzero after restriction, so some \(L_i\) is nonzero on
\(U_i\). Lemma~\ref{lem:flags} gives the claimed bound.
\end{proof}

\begin{remark}
For fixed real potentials \(u_i(j)\), the coordinate support of
\(L_i\) lies entirely in the cutoff
\[
 \left\{(j_1,\ldots,j_N):
 \sum_{a=1}^N u_i(j_a)
 \leq N\sum_jm_i(j)u_i(j)+O(1)\right\}.
\]
These cutoffs are permutation invariant. Thus if \(A\) is obtained
by reducing an integral tensor after a diagonal scaling of valuations
\(-u_i(j)\), the same obstruction applies to any approximation with
error valuation strictly greater than
\(N\sum_{i,j}m_i(j)u_i(j)+O(1)\) before scaling. Indeed the restricted
scaled error then reduces to zero. Reduction cannot increase the
slice dimensions of an integral tensor, even when its individual
slice summands have denominators. In each singleton space normalize
a basis matrix on a maximal minor of smallest valuation. The pivot
rows become the identity and all remaining entries are integral by
Cramer's rule. The resulting basis extends to an integral basis of
the ambient lattice, in which the complementary coordinate rectangle
vanishes before and after reduction.
\end{remark}

%% file: local.tex
\section{Approximation and products}\label{sec:local}
The link between a marginal bound and a slice obstruction is useful even when different legs have different entropy targets.

\begin{lemma}[Individual leg bounds]\label{lem:obstruction}
Suppose $(h,c)\in\mathcal R_v(T)$. For any $\eta>0$ and all sufficiently large $N$, any slice cover of an approximation to $T^{\boxtimes N}$ with error of valuation at least $N(c+\eta)$, or of norm at most $\exp[-N(c+\eta)]$ at infinity, has
\[
                  \dim U_i\ge \exp[N(h_i-\eta)]
                  \qquad\text{for some }i.
\]
The assertion holds over algebraic extensions at finite places. Given two such points for $T$ and $S$ at the same place, the assertion also holds for the sum of their parameters on $T\boxtimes S$.
\end{lemma}

\begin{proof}
By Section~\ref{sec:duality} choose a common majorization target $p$ with $\Gamma_v(T,p)\le c$ and $H(p_i)\ge h_i$. Apply Lemma~\ref{lem:regular}. By Schur concavity and continuity we can take a witness with marginal laws $m$ satisfying
\[
         H(m_i)>h_i-\eta/8,\qquad
         \sum_i m_i\cdot u_i<c+\eta/8,
\]
where $u$ denotes the log scaling at infinity or the valuation removed at a finite place. For two inputs do this separately, using the same tolerances. One may work on the actual leg supports, since projection onto them is contractive and cannot increase any covering dimension.

\paragraph{Finite place.}
Apply the integral changes, restrict each leg to words with total potential at most $N m_i\cdot u_i+O(1)$ and divide the retained coordinates by the corresponding scaling elements. The constants are chosen to include the tests of Lemma~\ref{lem:flags}. The error after scaling has strictly positive valuation, so the restricted approximation reduces to the restricted residual power. The last remark of Section~\ref{sec:flags} and the invariant cover bound there prove the claim for one input.

For two inputs we may take their optimizing sequences in the same valued extension, using the same ultrafilter, and impose the two sets of cutoffs separately. The total valuation loss is the sum, even for an arbitrary perturbation on the grouped legs. The residue is invariant under two independent groups $S_N$ permuting copies of the two inputs. The minimum-square filtration argument gives an invariant cover with at most a factor $k$ increase on each leg. The product tests still evaluate nontrivially, so on some leg the paired test is nonzero on that leg's invariant space. Contract the exceptional positions, project to the counts on the other positions and apply the column alternations of Lemma~\ref{lem:flags}, separately in each factor. The two sets of operators commute. Their joint output is a nonzero multiple of the product of the two standard alternating vectors, since each operator has one-dimensional image on the specified counts. Permuting independently gives linearly independent vectors indexed by pairs of standard tableaux. Thus the dimensions in that lemma multiply. This proves the assertion even if the original covering subspace on the grouped leg does not split.

\paragraph{Infinite place.}
Write $M=(\bigotimes_i\operatorname{diag}(e^{u_i}))BT$ for the scaled unit vector. Its marginal matrices are diagonal with entries $m_i$. Choose $0<\gamma<\eta/(8k)$. Project leg $i$ onto coordinate words for which the empirical means of $u_i$ and $-\log m_i$ differ from their expectations by at most $\gamma$. The restricted $M^{\boxtimes N}$ has norm tending to one by the law of large numbers and a union bound. Its squared flattening operator norm on leg $i$ is at most
$\exp[-N(H(m_i)-\gamma)]$: before the other projections the squared singular values are the products of the letter probabilities, and the other projections are contractions. The transformation from the original tensor power to this restriction has operator norm at most $\exp[N(\sum_i m_i\cdot u_i+k\gamma)]$.

Apply the same transformation to the approximant. Its distance from the restricted tensor tends to zero exponentially. The orthogonal projection onto the sum of its covering slabs is bounded in positive semidefinite order by the sum of their commuting projections. If the original covering dimensions are $r_i$, this implies
\[
               1-o(1)\le \sum_i r_i \exp[-N(H(m_i)-\gamma)] .
\]
For a pair of inputs the restricted tensors and transformations tensor together. Their operator norms multiply, as do their norms and the corresponding flattening bounds. This gives the desired conclusion in both cases.
\end{proof}

\subsection{Type covers and the precision curve}
A joint type $P$ records the empirical frequencies of letters e in a word of length $N$ over the product alphabet. There are at most $(N+1)^{\prod_i d_i}$ types. All entries of a fixed type can be covered on any chosen leg $i$ using at most $\exp[NH(P_i)]$ slices. At a finite place each such entry has valuation $NC_B(P)$. At infinity the squared norm of the type is at most $\exp[-2NC_B(P)]$, by the multinomial bound, including for unnormalized $T$.

For fixed $B$ at a finite place, keeping only types of cost less than $q_N/N$ preserves the required precision after undoing the change of basis. At infinity keep types with cost at most
\[
            \frac{-\log\delta_N+(\prod_i d_i+1)\log(N+1)}{N}.
\]
The discarded entries have total norm at most $\delta_N$. Cover each retained type on a leg with least marginal entropy. At a finite place the basis lies in a fixed finite extension. A $\mathbb Z_\ell$-linear retraction of its ring of integers onto $\mathbb Z_\ell$ fixing one exists by extending the primitive element one to a module basis. Extend the retraction linearly to the fields. Applying it to the approximant preserves the congruence and costs at most the extension degree in slice count, by expanding each singleton vector in a field basis.

Compactness of the supported simplex now gives the upper bound in Theorem~\ref{thm:curve}, taking the basis infimum after the limit. Its two displayed optimizations agree by Section~\ref{sec:duality}, since both are the largest $r$ with $((r,\ldots,r),a)\in\mathcal R_v(T)$. Denote this value by $F(a)$. It is nondecreasing, concave and upper semicontinuous by the region description, hence continuous on $[0,\infty)$. For $a>0$ apply Lemma~\ref{lem:obstruction} at any $0<b<a$ with $h_i=F(b)$ and $c=b$, send the tolerance to zero and then let $b\uparrow a$.

\paragraph{Zero budget at a finite place.}
Reduce the approximation
modulo $\ell$. The pivot argument of Section~\ref{sec:flags}
shows that this cannot increase the covering dimensions.
Write $A=\overline T$ over $\overline{\mathbb F}_\ell$.
Since every residue basis lifts, $F(0)$ is the minimum over
residue bases of the maximum of $\min_i H(P_i)$ on the support.

Choose a common target $p$ with $\Gamma_\ell(T,p)=0$ and
$H(p_i)\ge F(0)$, using Section~\ref{sec:duality}.
Thus in every residue basis the support admits a law with
marginals majorized by $p_i$. Compress $A$ to its flattening
images, deleting the forced trailing zeros of $p_i$.

Use the utilities $f_i$ of Section~\ref{sec:duality} and minimize
over residue bases the maximum of $\sum_i f_i(P_i)$ on the
support. A minimizing basis exists because only finitely many
support patterns occur. Write $X$ for the tensor in this basis
and $m_i$ for the unique maximizing marginals.
As before all their coordinates are positive, and
\[
 \sum_i\operatorname{dist}_2(m_i,K_i(p_i))^2
 \le \epsilon^2\sum_i\log d_i.
\]
Put $u_i=\nabla f_i(m_i)$, shifting one potential by a constant
so that $\max_{e\in\operatorname{supp}X}u(e)=0$.
First variation shows that the maximizing law is supported
on the tight entries $u(e)=0$. Order the $m_i$ decreasingly,
so the $u_i$ are increasing with the same ties.
Let $Y$ retain exactly the tight entries of $X$.

For any invertible block diagonal changes $C_i$ respecting the
ties, $CX$ is supported on $u(e)\le0$ and its tight part is
$CY$. By concavity,
\[
 \sum_i f_i(P_i)\le
 \sum_i f_i(m_i)+E_Pu
 \le \sum_i f_i(m_i)
\]
for every law on $CX$, since $\sum_i m_i\cdot u_i=0$.
Minimality of the chosen basis forces equality at a maximizing
law. Strict concavity forces its marginals to be $m_i$, and
equality forces it to be supported on $CY$.
For a block lower triangular change preserving the prescribed
tails, the weight-zero part of the transformed $Y$ is precisely
the transform by its diagonal blocks, since every strictly
lower block strictly increases weight.
Consequently $Y$ is balanced along the required flags.

Finally $Y$ is a diagonal degeneration of $X$. Indeed, the
equalities on tight entries and strict inequalities on the
remaining support admit rational weights with the same tight
set, by rational linear feasibility. Clear denominators and
apply the diagonal scalings $t^{-u_i(j)}$ with these integral
weights. Specialization at $t=0$ gives $Y$.
Applying the pivot argument over the $t$-adic valuation ring
to each tensor power shows that this specialization cannot
increase the covering dimensions.
Corollary~\ref{cor:flag-cover} now gives
\[
 \liminf_{N\to\infty}N^{-1}\log r_\ell(N)
 \ge \min_i H(m_i).
\]
Letting $\epsilon\downarrow0$ and using Schur concavity and
continuity proves the lower bound $F(0)$.

\paragraph{Zero budget at infinity.}
The only law of zero cost is the measurement law itself. Its marginal entropies are simultaneously minimized in local marginal eigenbases by concavity of entropy under doubly stochastic maps. Let $H_i$ be these spectral entropies. In the original unit tensor power every projection onto $r_i$ dimensions of leg $i$ captures squared norm at most
\[
              r_i\exp[-N(H_i-\gamma)]+O(e^{-b_\gamma N}),
              \qquad b_\gamma>0 .
\]
Indeed the sum of the largest $r_i$ eigenvalues bounds this mass. The words of surprisal below $N(H_i-\gamma)$ have exponentially small mass by bounded independent concentration on the nonzero alphabet. Summing over the slabs must capture at least $1-\delta_N^2=\exp[-o(N)]$. This proves the remaining endpoint of Theorem~\ref{thm:curve}.

\subsection{The product law}
In product bases on $T\boxtimes S$ any joint law induces separate laws for $T$ and $S$. Its marginal entropies are at most the sums of the individual entropies. Its cost is their sum at a finite place and at least their sum at infinity by nonnegativity of mutual information. To handle the intersection over bases, let $\Delta_k$ denote the probability simplex on the legs and fix $\theta\in\Delta_k$ and $\lambda>0$. Set
\[
 L_v(T)=\inf_B\max_P\left\{\sum_i\theta_i H(P_i)-\lambda C_B(P)\right\}.
\]
This is the support function of $\mathcal R_v(T)$ in direction $(\theta,-\lambda)$. Indeed the equality-multiplier argument of Section~\ref{sec:duality} gives, using its downward closed prefix set,
\begin{align*}
 L_v(T)&=\inf_{x\in\mathcal Q_v(T)}\max_{p\ {\rm decreasing}}
 \left\{\sum_i\theta_i H(p_i)-
 \lambda\sum_{i,j}(p_i(j)-p_i(j+1))x_{ij}\right\}\\
 &=\sup_p\left\{\sum_i\theta_i H(p_i)-\lambda\Gamma_v(T,p)\right\}.
\end{align*}
Here $p_i(d_i+1)=0$. For the first equality introduce separate marginal variables with entropy rewards and dualize their equality to the marginals of $P$. Sorting them opposite the potentials preserves the rewards and maximizes the objective. For the second equality apply Sion's theorem to the negative of
the displayed objective, with the compact convex product of
ordered probability simplices as the minimizing set and
$\mathcal Q_v(T)$ as the maximizing set. The negative entropy
terms are continuous and convex, and the remaining pairing is
bilinear. The fixed-basis equality-multiplier argument likewise
uses the compact product of the supported simplex and the
independent marginal simplices, with unrestricted multipliers.
The common-target description gives the assertion.

In product bases the two separate maxima bound the joint objective
from above. Taking the two basis infima gives
$L_v(T\boxtimes S)\le L_v(T)+L_v(S)$. The same inequality holds at
$\lambda=0$ by continuity from the right. Indeed, if $c_0$ is a lower
bound on costs, the support at price $\lambda$ is at most its value
at zero minus $\lambda c_0$. For the reverse limit test each fixed
point before taking the supremum. Pure cost directions follow from
the minimum valuation or negative log norm. All other directions
outside this cone are unbounded by monotonicity. The Minkowski sum
is closed since bounded sums force bounded summands by the entropy
upper bounds and cost lower bounds. Separation now gives
$\mathcal R_v(T\boxtimes S)\subseteq\mathcal R_v(T)+\mathcal R_v(S)$.

Conversely, take one point from each region.
Fix any allowed basis $B$ of the grouped product and write $h_i=h_i^T+h_i^S$
and $c=c_T+c_S$. If the required law does not exist, compactness
of the supported simplex gives $\rho>0$ such that
\[
 C_B(P)\le c+2\rho
 \quad\Longrightarrow\quad
 H(P_i)\le h_i-2\rho\quad\text{for some }i.
\]
Indeed otherwise a convergent sequence with vanishing slack
would give a feasible law. Choose $0<\eta<\rho$ and retain the types of cost at most
$c+2\eta$. Writing $d_j$ for the grouped leg dimensions, the
discarded error has valuation at least $N(c+2\eta)$ or norm at most
$(N+1)^{(\prod_j d_j)/2} e^{-N(c+2\eta)}$. Thus the paired lemma
applies with slack $\eta$ for large $N$. Assign
each retained type to one such deficient leg. The resulting
cover has, simultaneously for all $i$,
\[
 r_i\le (N+1)^{\prod_j d_j}
              \exp[N(h_i-2\rho)]
       <\exp[N(h_i-\eta)]
\]
for all sufficiently large $N$, contradicting the paired
assertion of Lemma~\ref{lem:obstruction}.
This proves the reverse inclusion and completes the product law.

\begin{corollary}[Direct sums]\label{cor:sum}
At a finite place fix $\theta\in\Delta_k$ and $\lambda\ge0$.
Write $Z(T)=\exp L_v(T)$, using the right limit at $\lambda=0$.
For a direct sum with disjoint labels on every leg,
$Z(T\oplus S)=Z(T)+Z(S)$.
\end{corollary}
\begin{proof}
First take $\lambda>0$. In block bases let $w$ be the probability of the first summand.
Conditioning on this label splits the cost linearly and adds its
binary entropy $h_2(w)$ to each marginal entropy. Taking the basis
infima independently gives
\[
 L_v(T\oplus S)\le\max_{0\le w\le1}
 \{h_2(w)+wL_v(T)+(1-w)L_v(S)\}=\log(Z(T)+Z(S)).
\]

For the reverse bound we need monotonicity under integral local
maps. For positive weights the same multiplier calculation as in
Section~\ref{sec:duality} gives
\[
 L_v(T)=\inf_{(B,u)\ {\rm feasible}}
        \sum_i\theta_i\log\sum_j\exp(-\lambda u_i(j)/\theta_i).
\]
Indeed, after dualizing the marginal equalities, shift one potential
so that the minimum slack is zero. The remaining supremum on leg
$i$ is that of $\theta_i H(x)-\lambda\langle x,u_i\rangle$ over
probability vectors $x$, giving the stated log sum.

Let $A_i$ be integral local maps with $AT\ne0$. In a feasible
source basis $B$ order each $u_i$ increasingly. By integral
invertible row operations put $A_i B_i^{-1}$ in a form with column
$j$ supported in the first $j$ rows. At step $j$, if any entries
remain in rows $j,j+1,\ldots$, pivot on one of least valuation
among the nonzero entries of that column in those rows. Earlier
columns are unchanged. Give target row $a$ the potential $u_i(a)$
when defined, and give any extra rows a common arbitrarily large
potential. Each nonzero matrix entry then carries a source letter
to a row of no larger potential. By the ultrametric inequality
these target potentials are feasible for $AT$. Their log sums
cannot exceed the source sums in the limit, so $Z(AT)\le Z(T)$.
This extends to zero weights by continuity, since the marginal
entropies are uniformly bounded in each fixed format.

For the unit diagonal $\Delta_D$ we have $Z(\Delta_D)=D$.
To see this, first note that its slice rank over any field is $D$
(cf.~\cite{BCC} for three legs).
Indeed, given a cover of total size less than $D$, contract the
last leg against a functional annihilating its covering space of
dimension $r$. One can choose such a functional with at least $D-r$
nonzero coordinates by prescribing ones on pivot coordinates of the
annihilator. The remaining diagonal then contradicts induction on
$k$, starting with matrix rank. This applies also to the diagonal of
size $D^N$. Hence in every residue basis the support admits a law
with uniform marginals. Otherwise compactness gives a strict deficit
below $\log D$ in the least marginal entropy, and the type cover
would have size less than $D^N$ for large $N$. Lifting that law to
the unit entries gives the lower bound on $Z$, and the opposite
bound follows from nonnegative costs and the entropy bound.

In the $N$th power of the direct sum project to strings containing exactly $j$ first labels. Independent permutations within each label string identify this restriction with the diagonal of size $\binom Nj$ times $T^{\boxtimes j}\boxtimes S^{\boxtimes(N-j)}$. Thus
\[
 Z(T\oplus S)^N\ge \binom Nj Z(T)^j Z(S)^{N-j}.
\]
The largest of these $N+1$ terms is at least
$(Z(T)+Z(S))^N/(N+1)$. Taking $N$th roots and letting $N\to\infty$ proves the reverse
bound. The identity at zero price follows by letting
$\lambda\downarrow0$.
\end{proof}

\subsection{Duality between precision and price}\label{sec:prices}
We now make explicit how much information the weighted functionals contain. Write $L_v(T;\theta,\lambda)$ for the function above, displaying both parameters. Assume $T$ is normalized at $v$. For the smallest budget required to achieve exponent $s$ write $b_v(s)=\inf\{a\ge0:F_v(a)\ge s\}$, with $\inf\varnothing=+\infty$.

\begin{corollary}\label{cor:dual}
For $a,s\ge0$ and $\Delta_k$ the simplex of probability vectors on the legs,
\begin{align}
 F_v(a)&=\inf_{\theta\in\Delta_k,\,\lambda>0}
        \{L_v(T;\theta,\lambda)+\lambda a\},\label{eq:dual-curve}\\
 b_v(s)&=\max\left\{0,\ \sup_{\theta\in\Delta_k,\,\lambda>0}
        \frac{s-L_v(T;\theta,\lambda)}{\lambda}\right\}.
 \label{eq:dual-budget}
\end{align}
\end{corollary}
\begin{proof}
The point $((s,\ldots,s),a)$ lies in $\mathcal R_v(T)$ precisely when $s\le F_v(a)$. The supporting half-spaces of this closed convex region suffice to test membership. Each finite supporting direction has nonnegative entropy coefficients and nonpositive cost coefficient, since one may decrease any entropy threshold or increase the cost. When all entropy coefficients vanish the only constraint is $a\ge0$. Otherwise normalize their sum to one. The supporting inequalities then read $s-\lambda a\le L_v(T;\theta,\lambda)$ for $\lambda>0$. The direction $\lambda=0$ follows by taking $\lambda\downarrow0$ in the support function, as in the product proof. Solving the same inequalities for $s$ or for a proves both identities, including at the endpoints.
\end{proof}

%% file: height.tex
\section{A height inequality for a common ordered marginal}
\label{sec:height}

Let \(T\in\bigotimes_{i=1}^k\mathbb Q^{d_i}\) be nonzero, where \(k\ge2\).
On each leg fix a weakly decreasing probability vector \(p_i\) of
length \(d_i\), and write \(p=(p_1,\ldots,p_k)\). All logarithms are
natural. We use the same ordered marginal bounds at every place, while
allowing the bases, probability laws and scaling potentials to vary
independently.

Recall that \(\Gamma_v(T,p)\) is the supremum over the allowed product
bases \(B\) of the minimum of \(C_B(P)\) subject to
\(P_i\preceq p_i\) for every \(i\). The laws are supported on the
nonzero entries of \(BT\). At a prime \(\ell\) the cost is the expected
valuation, normalized by \(v_\ell(\ell)=1\), and the basis changes are
invertible over the valuation ring of \(\overline{\mathbb Q}_\ell\).
At infinity the bases are unitary and the cost is
\[
 C_B(P)=\frac12\sum_e P(e)\log\frac{P(e)}{|(BT)_e|^2}.
\]
In particular, the reference measure at infinity need not have mass
one.

\begin{theorem}[Common-marginal height inequality]
\label{thm:common-marginal-height}
If \(\Gamma_\infty(T,p)<\infty\), then
\begin{equation}
 \boxed{\displaystyle
 \Gamma_\infty(T,p)+
 \sum_{\ell\ {\rm prime}}(\log\ell)\Gamma_\ell(T,p)
 \le -\frac12\max_{1\le i\le k}H(p_i).}
 \label{eq:common-marginal-height}
\end{equation}
For an integral tensor the finite-place summands are nonnegative, and
the sum denotes the supremum of its finite partial sums. For a rational
tensor only finitely many summands can be negative.
\end{theorem}

The proof uses a single integral pairing on a sequence of tensor
powers. The local scaling inequalities bound its divisibility at
finite places and its Hilbert--Schmidt norm at infinity. The entropy
term comes from the rank of the pairing. Controlling its nonzero
singular values requires an estimate on integral lattices inside the
tensor powers. The lattice input is the rectangular Specht estimate of
Chen and Yuan~\cite[Eq.~(1.3) and Proposition~5.1]{CY}. We give the
passage from rectangles to arbitrary diagrams below.

\subsection{Column lattices}

Equip \((\mathbb Z^d)^{\otimes N}\) with the Euclidean metric for which
the standard words are orthonormal. For a partition
\(\lambda\vdash N\) with at most \(d\) rows, define \(W_\lambda\) to be
the lattice generated by the following tensors. For each column of
height \(a\) choose a subset
\(\{j_1<\cdots<j_a\}\subseteq\{1,\ldots,d\}\), and form the
unnormalized alternant
\[
 \sum_{\sigma\in S_a}\operatorname{sgn}(\sigma)
 e_{j_{\sigma(1)}}\otimes\cdots\otimes e_{j_{\sigma(a)}}.
\]
Take the tensor product over the columns and allow all permutations
of the \(N\) positions. Different columns may use different subsets.

\begin{lemma}
\label{lem:height-column-support}
The complex span of \(W_\lambda\) contains the entire
\(S_N\)-isotypic component of shape \(\lambda\). Its span is invariant
under simultaneous changes of alphabet basis on the \(N\) positions.
Every word occurring in this span has multiplicity vector \(b\)
satisfying
\[
 \sum_{j=1}^s b_j^\downarrow\le\sum_{j=1}^s\lambda_j
 \qquad(1\le s\le d).
\]
The same support restriction holds over any characteristic-zero
extension field. Over a valuation ring, a change of alphabet by a
matrix with integral entries sends the column lattice into its scalar
extension to that ring.
\end{lemma}

\begin{proof}
The image of the column antisymmetrizer on the full tensor space is
spanned by the displayed products before permuting positions.
A Young symmetrizer with this antisymmetrizer on the left acts
nontrivially on the Specht module of shape \(\lambda\). In the
Schur--Weyl decomposition it acts on the Specht factor and as the
identity on the multiplicity factor. Taking all slot translates of
its image therefore gives the entire indicated isotypic component.

Multilinearity of alternation expands a transformed column into
standard alternants with coefficients given by minors of the change
of basis. This proves both the invariance and the integral assertion.
In a column of height \(a\), any \(s\) specified letters occur at most
\(\min(s,a)\) times. Summing over the columns gives the claimed
inequalities.
\end{proof}

For a Euclidean lattice \(E\) write
\(\operatorname{vol}(E)\) for its covolume in its real span. We use the
induced metric on sublattices and the orthogonal quotient metric on
torsion-free quotients. For a primitive sublattice \(A\subset E\),
orthogonal projection gives
\begin{equation}
 \operatorname{vol}(E)
 =\operatorname{vol}(A)\operatorname{vol}(E/A).
 \label{eq:height-volume-exact}
\end{equation}
The zero lattice has covolume one.

\begin{lemma}
\label{lem:height-column-volume}
Fix the alphabet dimensions and the number of legs. Let \(W\) be
either a column lattice \(W_\lambda\) or a tensor product of such
lattices on distinct legs, with partitions of \(N\). There is a
sequence \(\eta_N=o(N)\), uniform in the partitions, such that every
nonzero torsion-free quotient \(Q\) of \(W\) satisfies
\[
 \log\operatorname{vol}(Q)\le\eta_N\operatorname{rank}(Q).
\]
\end{lemma}

\begin{proof}
We first record a consequence of irreducibility. Suppose a finite
group acts isometrically on a lattice \(E\) and irreducibly on
\(E\otimes\mathbb Q\). Then every nonzero torsion-free quotient of
\(E\) has normalized log covolume at most
\[
 \gamma(E)=\frac{\log\operatorname{vol}(E)}
                  {\operatorname{rank}(E)}.
\]
Indeed, minimize normalized log covolume over nonzero primitive
sublattices of \(E\), choosing a minimizer of largest rank. A minimum
exists since covolumes in each rank are lengths of nonzero vectors
of the corresponding exterior lattice. For primitive sublattices
\(A,B\subset E\) we have
\[
 \operatorname{vol}\bigl((A+B)^{\mathrm{sat}}\bigr)
 \operatorname{vol}(A\cap B)
 \le \operatorname{vol}(A)\operatorname{vol}(B).
\]
To see this, first project away the span of \(A\cap B\). The volume
of the concatenated projected bases is at most the product of their
volumes, and saturation can only decrease the covolume. The rank
identity for sums and intersections now shows that the saturated
sum of two minimizers is a minimizer. Consequently the largest-rank
minimizer is invariant and must be \(E\). Applying
\eqref{eq:height-volume-exact} to the kernel proves the quotient
assertion.

For a fixed set of \(a\) letters, consider the orbit lattice generated
by a product of \(b\) identical column alternants of height \(a\),
under all permutations of their \(ab\) positions. This is the
rectangular Specht lattice of shape \((b^a)\) in the tensor-word
metric. Specifically, a word with each letter repeated \(b\) times
identifies with the row tabloid whose \(j\)-th row consists of the
positions bearing letter \(j\). This identification is isometric,
and the column alternant product corresponds to a polytabloid.
In this normalization the rectangular estimate of
Chen and Yuan~\cite[Eq.~(1.3) and Proposition~5.1]{CY} gives
\[
 \gamma(E_{a,b})=o(b)\qquad(b\longrightarrow\infty,\ a\ \text{fixed}).
\]
For \(a=1\) the normalized log covolume is zero. No factorial
normalization of the alternating tensors is used.

In a generator of \(W_\lambda\), group the columns by both height and
chosen subset of letters. For each group take its full rectangular
orbit lattice. The external tensor product of these lattices embeds
isometrically in the prescribed slots, lies in \(W_\lambda\), and
contains the original generator. The number of groups is bounded
in terms of \(d\). The same construction on several legs gives
generating lattices for their tensor product.

Each such generating lattice is absolutely irreducible over
\(\mathbb Q\) under the product of the corresponding symmetric groups,
since the rectangular Specht modules are absolutely irreducible in
characteristic zero. Normalized log covolumes add under Euclidean
tensor products, by the determinant formula for Kronecker products
of Gram matrices. The rectangular estimates thus give a uniform
upper bound \(\eta_N=o(N)\) on the normalized log covolumes of all
generating lattices. Indeed, for any fixed tolerance the groups of
sufficiently large width contribute at most that tolerance times
the sum of the widths, and the remaining boundedly many groups
contribute a bounded amount. By the irreducibility argument the same
bound holds for their torsion-free quotients.

Finally let \(Q\) be a torsion-free quotient of \(W\). Filter \(Q\)
by the saturations of the successive sums of the images of the
generating lattices, beginning with zero. Each nonzero successive
quotient contains the image of one generating lattice with finite
index. The map from that lattice to the successive quotient is a
contraction, since it is an isometric inclusion followed by
orthogonal quotient maps and restriction to the relevant subspace.
After dividing out its kernel, the absolute determinant is at most
one. Thus the covolume of the successive quotient is at most the
covolume of the corresponding quotient of the generating lattice.
Adding log covolumes by \eqref{eq:height-volume-exact} proves the
claim, since the successive ranks sum to \(\operatorname{rank}(Q)\).
In particular the estimate incurs no factor depending on the number
of generators.
\end{proof}

\subsection{Archimedean shape criterion}

For $\delta>0$ let $\Pi_{N,\delta}$ be the simultaneous orthogonal Schur--Weyl projection onto the sum of the diagram tuples for which each normalized row prefix is at most the corresponding prefix of $p_i$ plus $\delta$. Then
\[
 \Gamma_\infty(T,p)=
 \lim_{\delta\downarrow0}\limsup_{N\to\infty}
 -N^{-1}\log\|\Pi_{N,\delta}T^{\boxtimes N}\|_2 ,
\]
also with $\liminf$, using infinite cost at zero norm. For the lower bound, take any feasible $(B,u)$ at infinity. By Lemma~\ref{lem:height-column-support} all words in the selected isotypic spaces obey the prefix constraints. Summation by parts shows that the scaling on these words is at least
$\exp[N(\sum_i p_i\cdot u_i-O_u(\delta))]$. The projector commutes with the tensor powers of each local change. The scaled norm is at most one, giving the result after optimization.

For the reverse bound suppose the cost is finite and take the complex witness of Lemma~\ref{lem:regular}. For fixed $\delta$ choose its tolerance small enough that the prefixes of $m$ exceed those of $p$ by less than $\delta/2$. The normalized Schur shapes of the scaled state $M$ concentrate at $m$ by the spectrum estimation bound of Keyl and Werner~\cite{KW}. Indeed, on one leg with spectrum $m_i$ the probability of normalized shape $r$ is at most
$\operatorname{poly}(N)\exp[-ND(r\Vert m_i)]$.
The dimension of the isotypic space is at most a polynomial times $\exp[NH(r)]$ by the Weyl dimension formula and the multinomial bound on standard tableaux. Column dominance bounds the diagonal entries of the product marginal density matrix on the coordinate support of the isotypic space by $\exp[N\sum_j r_j\log m_i(j)]$ in marginal eigenbases. Its compression thus has operator norm at most this quantity. Multiplying by the dimension gives the claimed estimate. There are polynomially many shapes. Hence the selected projection retains squared norm tending to one on $M^{\boxtimes N}$.

The spectral projection onto words whose total log scaling differs from $N\sum_i m_i\cdot u_i$ by at most $N\eta$ also retains squared norm tending to one, by the law of large numbers. It commutes with the Schur projection, being a spectral projection of the positive diagonal scaling. On the intersection undoing the scaling retains norm at least
$(1-o(1))\exp[-N(\sum_i m_i\cdot u_i+\eta)]$.
Isometric inclusions from compressed supports intertwine the permutation projections. Sending the witness tolerance and $\eta$ to zero proves the formula.

\subsection{The integral pairing}

\begin{proof}[Proof of Theorem~\ref{thm:common-marginal-height}]
We first take \(T\) integral. By the archimedean shape criterion
proved above, there is a sequence \(N\to\infty\) and tuples of
partitions \(\lambda_i\vdash N\) such that the simultaneous
Schur--Weyl projection of \(T^{\boxtimes N}\) onto these shapes is
nonzero and every limit point of the normalized shapes is dominated
legwise by \(p\). Passing to a subsequence, write
\[
 \lambda_i/N\longrightarrow q_i,\qquad q_i\preceq p_i.
\]
Relabel the legs so that \(H(p_1)=\max_iH(p_i)\). Put
\(W_i=W_{\lambda_i}\) and \(W'=\bigotimes_{i>1}W_i\).
The standard coefficient pairing with \(T^{\boxtimes N}\) restricts to
an integral map
\[
 F_N:W_1\longrightarrow (W')^\vee .
\]
Here the dual carries the Euclidean dual metric. The selected
simultaneous component remains nonzero on these spaces by
Lemma~\ref{lem:height-column-support} and orthogonality of the real
isotypic projections.

The map intertwines the simultaneous permutations of the \(N\)
copies. Its restriction to the first-leg isotypic component of
shape \(\lambda_1\) is nonzero, so its rank \(r_N\) is at least the
dimension of the Specht module \([\lambda_1]\). For a partition
\(\lambda\) with at most \(d\) rows, the hook-length formula gives
\[
 \dim[\lambda]\ge
 \frac{N!}{\prod_{j=1}^d(\lambda_j+d)!}.
\]
Indeed each hook is at most the number of boxes weakly to its right
plus \(d\). Stirling's formula and Schur concavity yield
\begin{equation}
 \log r_N\ge NH(q_1)-o(N)\ge N\max_i H(p_i)-o(N).
 \label{eq:height-rank}
\end{equation}

If a positive integer \(g\) divides all pairings, consider \(F_N/g\)
on the quotient of \(W_1\) by its kernel. The source quotient has
covolume at most \(\exp(\eta_N r_N)\) by
Lemma~\ref{lem:height-column-volume}. The saturation \(J\) of the
image in \((W')^\vee\) has covolume at least
\(\exp(-\eta_N r_N)\). Indeed, primitivity makes the restriction
\(W'\to J^\vee\) surjective, and its quotient metric is the dual
of the induced metric on \(J\). The image itself has covolume at
least that of \(J\). Taking the ratio of image and source covolumes
bounds the product of the nonzero singular values of \(F_N/g\)
from below by \(\exp(-2\eta_N r_N)\). The arithmetic--geometric
mean inequality applied to their squares gives
\begin{equation}
 \|F_N\|_{\mathrm{HS}}\ge
 g\sqrt{r_N}\exp(-2\eta_N).
 \label{eq:height-determinant}
\end{equation}

\subsection*{Local estimates and passage to the limit}

The sequence of diagrams is chosen once, using only the
archimedean feasibility of the common target. It is independent
of the finite set of primes and of all subsequent choices of
local potentials. No simultaneous attainment of local optima
is required.

Fix a finite set \(S\) of primes. At each \(v\in S\cup\{\infty\}\)
choose independently a basis \(B_v\) and feasible potentials
\(u_{v,i}\) as in the dual formula~\eqref{eq:local-potential}, ordered increasingly within
each leg. Set
\[
 a_v=\sum_i p_i\cdot u_{v,i},\qquad
 a_{v,N}=\sum_i(\lambda_i/N)\cdot u_{v,i}.
\]
Opposite ordering and majorization give
\(\lim_N a_{v,N}=\sum_i q_i\cdot u_{v,i}\ge a_v\).
The potentials remain fixed as \(N\) varies.

At \(\ell\in S\), expand any integral pairing in the chosen basis.
The test vectors transform by the inverse transpose basis changes,
which are integral and preserve the scalar-extended column lattices.
Every contributing word on leg \(i\) has multiplicities dominated
by \(\lambda_i\). Feasibility and the rearrangement inequality
therefore give valuation at least \(Na_{\ell,N}\) for every nonzero
product of tensor entries in the expansion. Integral test
coefficients and the ultrametric inequality preserve this lower
bound. Since the original pairing is an integer, we may take
\[
 g_N=\prod_{\ell\in S}
 \ell^{\max\{0,\lfloor Na_{\ell,N}\rfloor\}}
\]
in \eqref{eq:height-determinant}.

At infinity the Hilbert--Schmidt norm is the norm of the orthogonal
projection of the coefficient tensor onto the complexified test
spaces, using their induced metrics. This identification follows
by evaluating in orthonormal bases of the real spans and then
complexifying. After the unitary basis changes the transformed test
spaces still have the support restriction of
Lemma~\ref{lem:height-column-support}. Complex conjugation in
identifying a space with its Hermitian dual preserves that restriction.
It follows that \(\|F_N\|_{\mathrm{HS}}\) is at most the Euclidean norm
of \((B_\infty T)^{\boxtimes N}\) on the words satisfying those
multiplicity bounds. On every such word the product of the diagonal
scalings is at least \(\exp(Na_{\infty,N})\). Hence
\[
 \|F_N\|_{\mathrm{HS}}
 \le e^{-Na_{\infty,N}}
 \left\|\left(\bigotimes_i
   \operatorname{diag}(e^{u_{\infty,i}})\right)B_\infty T\right\|_2^N
 \le e^{-Na_{\infty,N}}.
\]
Combining the two local estimates with
\eqref{eq:height-rank} and \eqref{eq:height-determinant}, dividing
by \(N\), and passing to the limit gives
\[
 a_\infty+\sum_{\ell\in S}(\log\ell)a_\ell
 \le -\tfrac12\max_i H(p_i).
\]
The choices at the finitely many places were independent. Taking
their separate suprema by the dual formula~\eqref{eq:local-potential} and then enlarging
\(S\) proves \eqref{eq:common-marginal-height} for integral tensors.

Finally, replacing \(T\) by \(xT\) for \(x\in\mathbb Q^\times\) adds
\(v_\ell(x)\) to each finite-place cost and subtracts \(\log|x|\)
from the archimedean cost. These changes cancel by the product
formula. Clearing denominators proves the rational case.
\end{proof}

\begin{remark}[Sharpness]
Let $T=\sum_{j=1}^d e_j^{\otimes k}$ and take uniform targets on every leg. In every product unitary basis $B$, the law $P(e)=|(BT)_e|^2/d$ has uniform marginals, since all one-leg density matrices of $T/\sqrt d$ are maximally mixed. Its cost is $-\frac12\log d$, also the unconstrained minimum by nonnegativity of relative entropy after normalization. Thus $\Gamma_\infty(T,p)=-\frac12\log d$. All finite-place costs are nonnegative, so Theorem~\ref{thm:common-marginal-height} forces every one of them to vanish.
\end{remark}

%% file: applications.tex
\section{Consequences for precision budgets}\label{sec:examples}

\subsection{A common rate at all places}

Let $T$ be a primitive integer tensor and let $F_v$ be the function in Theorem~\ref{thm:curve}, using $T/\|T\|_2$ at infinity. For $s\ge0$ put
\[
                 b_v(s)=\inf\{a\ge0:F_v(a)\ge s\}.
\]
If $b_\infty(s)$ is finite, then
\begin{equation}\label{eq:budget}
      b_\infty(s)+\sum_\ell(\log\ell)b_\ell(s)
           \le \log\|T\|_2-\tfrac12 s.
\end{equation}
Put $\widehat T=T/\|T\|_2$. By Theorem~\ref{thm:curve},
\[
 b_\infty(s)=\min_{\substack{p_i\ {\rm decreasing}\\ H(p_i)\ge s\ \forall i}}\Gamma_\infty(\widehat T,p).
\]
The target set is compact, the cost is lower semicontinuous by \eqref{eq:local-potential}, and normalization makes it nonnegative. Choose a minimizing tuple $p$. Then $\Gamma_\infty(T,p)=b_\infty(s)-\log\|T\|_2$, while $b_\ell(s)\le\Gamma_\ell(T,p)$ at every prime. Applying Theorem~\ref{thm:common-marginal-height} and using $\max_i H(p_i)\ge s$ proves \eqref{eq:budget}. Thus the precision curves constrain one another, even though the changes of basis are completely independent. If the entropy targets are different on different legs, the same proof with the joint regions replaces $s$ on the right by $\max_i h_i$.

\paragraph{Diagonal tensors at all budgets.}
For $T=\sum_{j=1}^d a_j e_j^{\otimes k}$ with nonzero relatively prime integer coefficients put $q_j=|a_j|^2/\|T\|_2^2$. The finite-place direct sum law and the free-support formula \cite[Theorem~4.6]{BV} give
\[
 L_\ell(T;\theta,\lambda)=\log\sum_j e^{-\lambda v_\ell(a_j)},\qquad
 L_\infty(\widehat T;\theta,2t)=(1+t)\log\sum_j q_j^{t/(1+t)}.
\]
The second formula also follows from the diagonal certificate in Section~\ref{sec:bv}. Thus for $0\le s\le\log d$,
\[
 b_\ell(s)=\min_{H(P)\ge s}\sum_j P(j)v_\ell(a_j),\qquad
 b_\infty(s)=\tfrac12\min_{H(P)\ge s}D(P\Vert q).
\]
Indeed, maximizing entropy minus the respective cost times its price gives exactly the two log sums by Gibbs' formula. The closed convex regions obtained by decreasing the entropy and increasing the cost therefore have the supporting half-spaces of Corollary~\ref{cor:dual}. At $s=\log d$ both minima force the uniform law. Integer factorization then gives equality in \eqref{eq:budget}.

\subsection{The threshold for a finite group}\label{sec:group}

Let $G$ have order $d$ and let $T(g_1,\ldots,g_k)=\mathbf 1_{\{g_1\cdots g_k=1\}}$ in the group bases, with multiplication in the indicated order. For $k=3$, Sawin \cite[Lemmas~7--8]{Sawin} proved an exponential saving in slice rank over $\mathbb F_\ell$ when $\ell$ divides $d$ and applied it to multiplicative matchings. Inverting the last coordinate identifies the multiplication tensor with this one. At precision $q_N=1$ the two rank problems agree: a residue decomposition lifts term by term and a characteristic-zero cover reduces by the pivot argument of Section~\ref{sec:flags}. How far does the saving persist when $q_N$ grows linearly with $N$?

\begin{corollary}\label{cor:group}
Write $d_\rho$ for the complex irreducible character degrees of $G$, with one term per irreducible representation. Then
\[
 b_\ell(\log d)=\frac{k-2}{2}\left(v_\ell(d)-
               \frac1d\sum_\rho d_\rho^2 v_\ell(d_\rho)\right).
\]
The limiting exponent is $\log d$ precisely at and above this threshold.
\end{corollary}
\begin{proof}
Put $v=v_\ell$ and take all $p_i$ uniform. By Theorem~\ref{thm:curve} only this target can achieve $\log d$, so the required budget is $\Gamma_\ell(T,p)$. For any nonzero tensor $X$ of the same format put $m(X)=\min_e v(X_e)$. At uniform targets,
\[
 \Gamma_\ell(X,p)=
 \sup_{A_i\in{\rm GL}_d(\overline{\mathbb Q}_\ell)}
 \left\{m((\bigotimes_i A_i)X)-\frac1d\sum_i v(\det A_i)\right\}.
\]
Indeed, write each map by elementary divisors as a diagonal scaling between integral invertibles. The left integral factors preserve $m$. Take the negatives of the diagonal valuations as potentials and add the resulting minimum entry valuation to one leg to get a feasible tuple in \eqref{eq:local-potential}. Conversely rational feasible potentials give diagonal scalings, and arbitrary feasible potentials may be approximated from below by rational ones. Consequently applying invertible maps $A_i$ to $X$ adds $d^{-1}\sum_i v(\det A_i)$ to its cost.

Let $U$ be the direct sum of the tensors $\operatorname{tr}(X_1\cdots X_k)$ on matrix units of size $d_\rho$. We show $\Gamma_\ell(U,p)=0$. The support consists of lists $(\rho,a_i,a_{i+1})$ with cyclic indices. Choose $\rho$ with probability $d_\rho^2/d$ and then choose the $a_i$ independently and uniformly in that block. All marginals are uniform.

Choose integers $z_{i,\rho,a}$ so the weights $z_{i,\rho,a}-z_{i+1,\rho,b}$ are distinct within each leg, by avoiding finitely many proper hyperplanes. Every support word has total weight zero. Order each leg by increasing weight. By integral invertible row operations put each $A_i$ in lower triangular form, starting with the last column, using a pivot of least valuation among the remaining rows and clearing above it. At each original support word the transformed entry is the product of the corresponding diagonal entries. Any other contributing word would have strictly smaller total weight. Averaging valuations with the stated law gives $m((\bigotimes_i A_i)U)\le d^{-1}\sum_i v(\det A_i)$. Equality holds for the identity.

Realize the representations over a splitting field in $\overline{\mathbb Q}_\ell$. Put
\[
 F_{(\rho,a,b),g}=\rho(g)_{ab},\qquad
 D=\bigoplus_\rho(d_\rho/d)I_{d_\rho^2},
\]
and let $J$ transpose the matrix units in each block. The regular character identity~\cite{Serre} gives
\[
 (F^\top D J F)_{g,h}
 =d^{-1}\sum_\rho d_\rho\,\operatorname{tr}(\rho(gh))
 =\mathbf 1_{\{gh=1\}}.
\]
Thus $F$ is invertible and $2v(\det F)=-v(\det D)=d\,v(d)-\sum_\rho d_\rho^2v(d_\rho)$. The same identity yields
$T=(F^\top D\otimes(F^\top)^{\otimes(k-1)})U$.
The determinant correction gives $\Gamma_\ell(T,p)=(k-2)v(\det F)/d$.
\end{proof}

For abelian groups the threshold is $(k-2)v_\ell(d)/2$. For
$k=3$ and $\ell=2$, the character degrees $1,1,2$ of $S_3$ give
$1/6$, whereas the cyclic group of order six gives $1/2$.

\begin{corollary}[Equality at full entropy]\label{cor:group-equality}
For the group tensor above, the difference between the right and
left sides of \eqref{eq:budget} at $s=\log d$ is
\[
                 \frac{k-2}{2d}\sum_\rho d_\rho^2\log d_\rho .
\]
For $k\ge3$ the budget inequality is therefore an equality at full
entropy if and only if $G$ is abelian.
\end{corollary}
\begin{proof}
The rows of each one-leg flattening have disjoint supports of
size $d^{k-2}$. Thus $\|T\|_2^2=d^{k-1}$ and each normalized marginal
is $I_d/d$. The zero-budget formula at infinity gives
$b_\infty(\log d)=0$. Multiplying Corollary~\ref{cor:group} by
$\log\ell$ and summing over primes gives
\[
 \sum_\ell(\log\ell)b_\ell(\log d)
 =\frac{k-2}{2}\left(\log d-\frac1d\sum_\rho d_\rho^2\log d_\rho\right)
\]
by integer factorization. Subtracting from
$\log\|T\|_2-\tfrac12\log d$ proves the identity. For $k\ge3$
the difference vanishes exactly when every irreducible character
has degree one, equivalently when $G$ is abelian~\cite{Serre}.
\end{proof}

The threshold does not specify the curve below it. We first
compute the curve for a cyclic group of prime order and then use
it to handle a class of nonabelian groups.

\subsection{Addition in a prime field}\label{sec:prime}

Let $\ell$ be prime, and let $T(x_1,\ldots,x_k)$ indicate
$x_1+\cdots+x_k=0$ in $\mathbb F_\ell$, with integer entries. The precision curve at $\ell$ is
\[
 F_\ell(a)=\max\{ H(P):P\text{ on }\{0,\ldots,\ell-1\},\
                  E_P j\le(\ell-1)(1+a)/k\}.
\]
We give an independent finite-size argument. It avoids the lifting theorem and exhibits the scaling that reveals the residual symmetry.

Write $L=(\ell-1)N$, $B=L+(\ell-1)q_N-1$ and
$D_j=[z^j](1+\cdots+z^{\ell-1})^N$. Choose nonnegative integral $t_i$ differing by at most one, of sum $\min(B,\lfloor kL/2\rfloor)$. Then
\[
       \min_i D_{t_i}\le r_\ell(N)\le
         \min\left(\ell^N,k\sum_{j\le \lfloor B/k\rfloor}D_j\right).
\]
To see the upper bound use the unimodular rows $(X-1)^j$ in the cyclic group basis $1,X,\ldots,X^{\ell-1}$ in every position. For a primitive root of unity $\zeta$ of order $\ell$ put $\pi=\zeta-1$, so $v_\pi(\ell)=\ell-1$. At row words $a_i$ character orthogonality gives the entry
\[
     \ell^{-N}\sum_{x\in\mathbb F_\ell^N}
                 \prod_{i,j}(\zeta^{x_j}-1)^{a_{ij}}.
\]
Its $\pi$-valuation is at least $\sum_i|a_i|-L$, where $|a_i|$ is the digit sum. Below the precision cutoff some leg must have degree at most $\lfloor B/k\rfloor$.

For the lower bound on every leg retain $|a_i|\le t_i$, multiply the retained rows by $\pi^{t_i-|a_i|}$, and multiply the tensor by $\ell^N\pi^{-\sum_i t_i}$. The transformed error has positive $\pi$-valuation. The exact tensor is integral and reduces to
\[
       (f_1,\ldots,f_k)\longmapsto
             \sum_{x\in\mathbb F_\ell^N}\prod_i f_i(x)
           \qquad(f_i\in V_{t_i}),
\]
where $V_t$ consists of functions spanned by monomials of total degree at most $t$ with every exponent below $\ell$. Indeed $(\zeta^x-1)/\pi$ reduces to $x$. The form is invariant under common affine substitutions and nonzero: distribute $\ell-1$ units of degree per variable among legs within their caps, possible since $\sum t_i\ge L$. The product then sums to $(-1)^N$.

Every nonzero invariant subspace of $V_t^*$ has dimension at least $D_t$. To prove this, the top quotient of $V_t$ is the degree-$t$ piece modulo $x_i^\ell$, since reducing $x_i^\ell$ to $x_i$ lowers degree. It is irreducible under the finite general linear group. Indeed interpolation in the parameter of $x_i\mapsto x_i+u x_j$ extracts the transfer of $b$ units from $i$ to $j$, with coefficient $\binom{a_i}b$ and overflow killed. The polynomial in $u$ has degree at most $\ell-1$. Transferring back $b$ units gives a diagonal operator nonzero precisely when $b\le\min(a_i,\ell-1-a_j)$. For different exponent words $a$ and $c$ of equal sum choose $a_i>c_i$ and $a_j<c_j$. The indicated minimum is strictly larger for $a$. Products of these tests isolate any chosen term, and transfers connect all words in the layer. A submodule hitting the top therefore surjects onto it. Translation differences of top lifts hit the next layer by partial differentiation: any word of degree $t-1$ can be augmented in some nonsaturated digit. Induction gives the entire space. Taking annihilators proves the claim on the dual.

Finally apply the minimum-square filtration argument of Section~\ref{sec:flags} to the affine group on the dual legs. In an invariant minimizing filtration the largest weight on leg $i$ has multiplicity at least $D_{t_i}$. The sum of the largest weights is at least one, and the sum of all weights is the original covering cost. This proves the lower bound by reduction. The logarithmic limit follows by types: for an exact target digit sum, floor the expected counts of the entropy maximizer at that mean and fill the fewer than $\ell$ remaining positions to the required sum. The missing sum is an integer between zero and the total capacity of these positions. Symmetry and concavity put the unconstrained maximum at mean $(\ell-1)/2$. For three binary legs the resulting curve is binary entropy at $\min((1+a)/3,1/2)$.

\subsection{The full curve for a class of semidirect products}
\label{sec:semidirect}

Write $T_G$ for the ordered product tensor of $G$ and $F_{\ell,G}$
for its precision curve. The single prime-field curve
$f=F_{\ell,C_\ell}$ from Section~\ref{sec:prime} determines the
answer for the following groups. Put
\[
 z(\lambda)=\exp\!\left(\sup_{b\ge0}\{f(b)-\lambda b\}\right).
\]
The supremum may be restricted to $0\le b\le(k-2)/2$.

\begin{theorem}\label{thm:semidirect}
Let $G=H\rtimes A$, where $\ell\nmid |H|$ and
$A\cong(C_\ell)^m$. Choose one irreducible character $\chi$ of $H$
from each orbit of $A$ on $\operatorname{Irr}(H)$. Let $B_\chi$
be its stabilizer and put
$r_\chi=\dim_{\mathbb F_\ell}B_\chi$ and
$n_\chi=[A:B_\chi]\chi(1)$. For all $a\ge0$,
\[
 F_{\ell,G}(a)=\inf_{\lambda>0}
 \left\{\lambda a+\log\sum_\chi n_\chi^2 z(\lambda)^{r_\chi}\right\}.
\]
\end{theorem}

\begin{proof}
We first split the group algebra over the valuation ring
$\mathcal O$ of $\overline{\mathbb Q}_\ell$. Write
$\tau_J(x)=[1_J]x$ on a group algebra. In the group basis $T_G$ is
the form $\tau_G(x_1\cdots x_k)$. We claim that
\begin{equation}\label{eq:orbit-blocks}
 \mathcal O[G]\simeq\bigoplus_\chi
       \operatorname{Mat}_{n_\chi}(\mathcal O[B_\chi]),
 \qquad
 \tau_G=\sum_\chi\frac{\chi(1)}{|H|}
              \tau_{B_\chi}\circ\operatorname{tr}.
\end{equation}

Realize the irreducible representations of $H$ on stable lattices
over a finite splitting extension, by summing the translates of any
full lattice. The Fourier matrix of Section~\ref{sec:group} for $H$
is integral, and $F^\top D J F$ is a permutation matrix with $D$
integral. Hence $F$ is invertible over $\mathcal O$ and every
$d/|H|$, $d=\chi(1)$, is a unit. Thus $\mathcal O[H]$ splits into
full matrix algebras, with $\tau_H$ equal to $d/|H|$ times the
ordinary trace on each block.

Fix a representative with central idempotent $e$ and write
$B=B_\chi$, $R=e\mathcal O[H]\cong\operatorname{Mat}_d(\mathcal O)$.
The corner $e\mathcal O[G]e$ is the sum of the spaces $Rb$ for
$b\in B$, since the other translates of $e$ are orthogonal to $e$.
For $b\in B$ we can write $bxb^{-1}=U_b x U_b^{-1}$ for all $x\in R$ with
$U_b\in{\rm GL}_d(\mathcal O)$. Indeed the images of the matrix units
form another system of matrix units. The diagonal ones split the
free module into rank-one summands, free over the local ring.
Transporting a generator of the first by the other matrix units
gives the required basis.

Take $U_1=I$ and write $U_bU_c=\alpha(b,c)U_{bc}$ with scalar units
$\alpha(b,c)$. Let $D_b=\det U_b$ and
$P_b=\prod_{x\in B}\alpha(b,x)$. Taking determinants and multiplying
the cocycle identity over $x$ give
\[
 \alpha(b,c)^d=D_bD_c/D_{bc},\qquad
 \alpha(b,c)^{|B|}=P_bP_c/P_{bc}.
\]
As $\ell\nmid d$, choose integers $u,v$ with $ud+v|B|=1$.
Dividing each $U_b$ by $D_b^u P_b^v$ makes the matrices a
representation. The elements $U_b^{-1}b$ in the corner now commute
with $R$ and multiply according to the group law of $B$.
This identifies the corner with $\operatorname{Mat}_d(\mathcal O[B])$.

For coset representatives $t_i$ of $A/B$, the map
$E_{ij}\otimes x\mapsto t_i x t_j^{-1}$ on matrices over the corner
identifies them with the entire orbit block. Indeed
$e t_j^{-1}t_l e$ vanishes for $j\ne l$, and the conjugate
idempotents sum to the identity of this block. Only diagonal
positions with $B$-label $1$ contribute to $\tau_G$. On those
positions conjugation preserves the identity coefficient, giving
\eqref{eq:orbit-blocks}. In particular the trace in that formula
is unnormalized.

Let $\bar\theta=(1/k,\ldots,1/k)$. For a group tensor the region
is invariant under cyclic permutation of the legs. Averaging a
point over this action sets all entropy coordinates equal to their
mean without changing the cost. By the support interpretation,
\[
 L_\ell(T_G;\bar\theta,\lambda)
  =\sup_{b\ge0}\{F_{\ell,G}(b)-\lambda b\}
  =\min_\theta L_\ell(T_G;\theta,\lambda).
\]
The last equality follows also by averaging the weights in the
convex support function. Thus only uniform weights are needed in
\eqref{eq:dual-curve}.

Write $M_{n,k}$ for the form $\operatorname{tr}(X_1\cdots X_k)$
on matrix units. The uniform-target argument for $U$ in
Section~\ref{sec:group} applies to a single block and gives
$L_\ell(M_{n,k};\bar\theta,\lambda)=2\log n$.
Equation~\eqref{eq:orbit-blocks} identifies $T_G$ by integral basis
changes with a direct sum of $M_{n_\chi,k}\boxtimes T_{B_\chi}$
up to units. Each $T_{B_\chi}$ is a product of $r_\chi$ copies of
$T_{C_\ell}$, with the scalar $1$ for the empty product. The product
law and Corollary~\ref{cor:sum} give the asserted log sum. Applying
\eqref{eq:dual-curve} proves the formula, including the zero endpoint.
\end{proof}

\paragraph{The symmetric group on three letters at $2$.}
For $S_3=C_3\rtimes C_2$ the trivial character has stabilizer $C_2$
and the other two characters form one free orbit. The sum in the
theorem is $4+z(\lambda)$. For $k=3$ an explicit parametrization is
\[
 \begin{aligned}
 Z(x)&=x^{-1/3}(1-x)^{-2/3},&
 a(x)&=\frac{Z(x)}{4+Z(x)}(3x-1),\\
 F_{2,S_3}(a(x))&=\log(4+Z(x))
       +\frac{a(x)}{3}\log\frac{1-x}{x},&
 &\frac13\le x\le\frac12 .
 \end{aligned}
\]
Indeed, at price $\lambda=\frac13\log((1-x)/x)$ the binary entropy
formula gives a maximizer $b=3x-1$ and $z(\lambda)=Z(x)$.
The negative derivative of $\log(4+z(\lambda))$ is $a(x)$,
so this price minimizes the convex objective. The endpoint at
price zero follows by continuity. Since $Z(x)$ is nondecreasing
on this interval, $a(x)$ increases strictly from $0$ to $1/6$.
The exponent therefore rises from $\log(4+3/2^{2/3})$ to $\log 6$
and stays there, in agreement with Corollary~\ref{cor:group}.

%% file: measurement.tex
\section{A single-copy formula at positive price}
\label{sec:bv}

Let \(T\in V_1\otimes\cdots\otimes V_k\) be a nonzero complex tensor,
where \(k\ge 2\) and \(V_i=\mathbb C^{d_i}\) carries its standard
Hermitian structure. All logarithms are natural. Fix a probability
vector \(\theta=(\theta_1,\ldots,\theta_k)\) and a parameter
\(0<\alpha<1\), and put
\[
                       t=\frac{\alpha}{1-\alpha}.
\]
For a nonzero tensor \(Y\), write \(\sigma_i(Y)\) for the reduced
density matrix of \(Y/\|Y\|_F\) on \(V_i\). We use \(H\) for both
Shannon entropy and von Neumann entropy. For a probability distribution
\(P\) and a nonnegative array \(\mu\), set
\[
 D(P\Vert\mu)=\sum_{e:P(e)>0}P(e)\log\frac{P(e)}{\mu(e)},
\]
with value \(+\infty\) if the support inclusion fails. The array
\(\mu\) need not have mass one.

The support function $L_\infty$ of Section~\ref{sec:local} at price $\lambda=2t$ is the measurement functional below. In particular Theorem~\ref{thm:common} already gives its additivity. We give a second proof that also certifies the accuracy of every proposed scaling and provides the normalized state used in Section~\ref{sec:loss}. The measurement and local-contraction functionals are
\begin{align}
 R_t(T)
 &=\min_{U_i\ {\rm unitary}}\;
       \max_P\left\{\sum_i\theta_i H(P_i)
                         -tD(P\Vert|UT|^2)\right\},
 \label{eq:bv-measurement}\\
 C_t(T)
 &=\sup_{\substack{\|A_i\|_{\rm op}\le1\\AT\ne0}}
       \left\{\sum_i\theta_i H(\sigma_i(AT))
                         +t\log\|AT\|_F^2\right\}.
 \label{eq:bv-contraction}
\end{align}
Here \(UT=(\bigotimes_i U_i)T\), and likewise for other tuples of
local maps. In \eqref{eq:bv-measurement}, \(P\) ranges over joint
probability distributions on the measurement outcomes, with
\(P_i\) its \(i\)-th marginal. In \eqref{eq:bv-contraction} one may
take square contractions, since an output isometry preserves both
the norm and the nonzero marginal spectra.

Write \(E_t\) for the logarithmic spectral functional of
\cite[Theorem~1.1, Corollary~4.9 and Proposition~4.10]{Vrana},
in natural logarithms and with \(t=\alpha/(1-\alpha)\).
The contraction and measurement characterizations
\cite[eqs.~(2)--(4), (29), Corollary~3.12 and Theorem~3.13]{BV}
give
\[
 E_t(T)=\lim_{N\to\infty}\frac{C_t(T^{\boxtimes N})}{N}
       =\lim_{N\to\infty}\frac{R_t(T^{\boxtimes N})}{N},
 \qquad C_t(T)\le E_t(T)\le R_t(T).
\]
Powers and products group corresponding legs. In particular \(E_t\)
is additive on products by the spectral-point property \cite{Vrana}.
All three quantities increase by
\(t\log|z|^2\) under multiplication of the tensor by a nonzero
scalar \(z\).

\begin{theorem}[Single-copy measurement formula]
\label{thm:bv-single}
For every nonzero complex tensor,
\[
                         R_t(T)=E_t(T).
\]
In particular, for tensors of the same order,
\[
                 R_t(T\boxtimes S)=R_t(T)+R_t(S).
\]
The local-contraction functional can be strictly smaller. Its
single-copy equality criterion is given in
Theorem~\ref{thm:bv-equality} below.
\end{theorem}

We prove the theorem together with an explicit certificate for the
accuracy of an arbitrary invertible scaling.

\subsection{A variational formula and a certificate}

Put \(I=\{i:\theta_i>0\}\). In all scaling formulas below, \(g_i=I_{d_i}\)
for \(i\notin I\). For invertible \(g_i\) on the remaining legs define
\[
 J_T(g)=t\log\|gT\|_F^2+
       \sum_{i\in I}\theta_i
       \log\operatorname{Tr}(g_i g_i^*)^{-t/\theta_i}.
\]
Let \(M=gT/\|gT\|_F\), and write
\[
 \sigma_i=\sigma_i(M),\qquad
 \tau_i=\frac{(g_i g_i^*)^{-t/\theta_i}}
                   {\operatorname{Tr}(g_i g_i^*)^{-t/\theta_i}}
                 \quad(i\in I).
\]
For density matrices we use the quantum relative entropy
\(D(\sigma\Vert\tau)=
\operatorname{Tr}\sigma(\log\sigma-\log\tau)\), with the usual
support convention.

\begin{proposition}[Two-sided certificate]
\label{prop:bv-certificate}
For every such scaling,
\begin{equation}
 \boxed{\quad
 J_T(g)-\sum_{i\in I}\theta_iD(\sigma_i\Vert\tau_i)
       \ \le\ E_t(T)\ \le\ R_t(T)\ \le\ J_T(g).
 \quad}
 \label{eq:bv-certificate}
\end{equation}
Moreover, \(R_t(T)=\inf_g J_T(g)\). After compression to the
flattening images this infimum is attained, and every minimizer
satisfies \(\sigma_i=\tau_i\) for all \(i\in I\).
\end{proposition}

\begin{proof}
We first establish the variational formula. Fix a measurement basis
and put \(\mu=|UT|^2\). For \(i\in I\), the entropy variational
identity gives
\[
 \theta_i H(P_i)=\inf_{x_i\in\mathbb R^{d_i}}
 \left\{\theta_i\log\sum_j e^{-2tx_i(j)/\theta_i}
                         +2t\sum_jP_i(j)x_i(j)\right\}.
\]
Set \(x_i=0\) on passive legs. Sion's theorem~\cite[Corollary~3.3]{Sion} exchanges the infimum
over \(x\) with the maximum over the compact simplex supported on
\(\operatorname{supp}\mu\). The objective is convex and continuous
in \(x\), and concave and continuous in \(P\) on this simplex.
The remaining maximization is the Gibbs variational formula
\[
 \max_P\left\{2t\sum_i E_{P_i}x_i-tD(P\Vert\mu)\right\}
 =t\log\sum_e\mu(e)\exp\left(2\sum_i x_i(e_i)\right).
\]
Minimizing also over \(U\) gives \(\inf_g J_T(g)\) by singular value
decomposition. Left unitary factors do not affect the objective.
On passive legs the measurement unitary disappears from the norm.

For the lower bound fix \(g\). By output unitary changes assume
\[
                  g_i=\operatorname{diag}(e^{x_i(j)})U_i .
\]
Put \(z=\log\|gT\|_F\), and let
\(b_i=\sum_j(\sigma_i)_{jj}x_i(j)\), with \(b_i=0\) on passive
legs. Direct expansion gives
\begin{equation}
 J_T(g)-\sum_{i\in I}\theta_iD(\sigma_i\Vert\tau_i)
   =\sum_i\theta_i H(\sigma_i)+2t\left(z-\sum_i b_i\right).
 \label{eq:bv-filter-value}
\end{equation}

Fix \(\eta>0\). On the \(i\)-th active leg of \(M^{\boxtimes N}\)
let \(\Pi_i\) project onto the coordinate words \(j_1,\ldots,j_N\)
satisfying
\[
                  \sum_{s=1}^N x_i(j_s)\le N(b_i+\eta).
\]
On passive legs take the identity. The squared norm removed by each
projection tends to zero by the law of large numbers applied to the
diagonal of \(\sigma_i\). The projections commute, so their product
\(\Pi\) satisfies \(\|\Pi M^{\boxtimes N}\|_F^2=1-o(1)\).

The operators
\[
                 A_{i,N}=e^{-N(b_i+\eta)}\Pi_i g_i^{\otimes N}
                       \qquad(i\in I)
\]
are contractions. Take identities elsewhere. Their joint output on
\(T^{\boxtimes N}\) has log squared norm
\[
 2N\left(z-\sum_i b_i-|I|\eta\right)+o(1).
\]
Its normalization converges in norm to \(M^{\boxtimes N}\).
Consequently its marginal entropies are \(NH(\sigma_i)+o(N)\):
the marginal trace distances tend to zero, and the entropy continuity
bound~\cite{Aud} in dimension \(d_i^N\) costs at most
\(\delta N\log d_i+h_2(\delta)\) for trace distance \(\delta\),
where \(h_2\) denotes binary entropy in natural units.
Substitute these contractions into \eqref{eq:bv-contraction}, divide
by \(N\), and let \(N\to\infty\) followed by \(\eta\downarrow0\).
Equation~\eqref{eq:bv-filter-value} gives the first inequality
of \eqref{eq:bv-certificate}.

We next justify compression and attainment. Let \(J:W_i\to V_i\)
be the isometric inclusion of the flattening image on one active
leg. The restriction \(g_iJ\) has the same effect on the tensor norm
as \((J^*g_i^*g_iJ)^{1/2}\). Eigenvalue interlacing shows that the
inverse power trace for this compressed scaling is at most the
original one. Conversely, extend a compressed scaling by a scalar
tending to infinity on \(W_i^\perp\). The additional inverse power
trace tends to zero and the tensor norm is unchanged. Thus the
infimum is unchanged by compression. The contraction functional and
its regularization are unchanged as well, by restriction and
extension of contractions.

Assume now full flattening ranks. Independent positive scalar
multiples of the \(g_i\) leave \(J_T\) unchanged. Normalize their
least singular values to one. The trace terms are then nonnegative.
If \(s_i>0\) is the least singular value of the \(i\)-th flattening
of \(T\), then
\[
                 \|gT\|_F\ge\|g_i^{(i)}T\|_F
                            \ge s_i\|g_i\|_F .
\]
Here the superscript denotes action on a single leg. Sublevel sets
in this normalization are compact, giving a minimizer.

Finally, vary one active scaling by \(g_i(s)=e^{sX}g_i\), where
\(X=X^*\). Differentiation at zero gives
\[
             \left.\frac{d}{ds}J_T(g(s))\right|_{s=0}
                      =2t\operatorname{Tr}X(\sigma_i-\tau_i).
\]
Indeed the inverse matrix in the trace term becomes
\(e^{-sX}(g_ig_i^*)^{-1}e^{-sX}\), and differentiation under the
trace gives the displayed expression for every positive real
power. Stationarity for all Hermitian \(X\) proves the assertion.
\end{proof}

\begin{proof}[Proof of Theorem~\ref{thm:bv-single}]
At a minimizer on the compressed spaces every relative entropy in
\eqref{eq:bv-certificate} vanishes. The compression argument gives
the equality on the original spaces. Additivity follows from that
of \(E_t\). Alternatively, the tensor product of two optimal
scalings again satisfies \(\sigma_i=\tau_i\), since both normalized
matrices factor on grouped legs. Its certificate has zero gap.
\end{proof}

\begin{remark}
The gap in \eqref{eq:bv-certificate} is computable from the scaled
tensor and the local matrices alone. In particular, a bound
\(\sum_{i\in I}\theta_iD(\sigma_i\Vert\tau_i)\le\varepsilon\) certifies
absolute error at most \(\varepsilon\) in the logarithmic functional.
The certificate requires no estimate of the condition number of an
unknown optimal scaling.
\end{remark}

\paragraph{Recovering both approximation curves.}
Restore the dependence on $\theta$ and let $\|T\|_F=1$. By definition $R_t(T)=L_\infty(T;\theta,2t)$. Theorem~\ref{thm:bv-single} and Corollary~\ref{cor:dual} therefore give
\begin{align*}
 F_\infty(a)&=\inf_{\theta\in\Delta_k,\,t>0}
                 \{E_{t,\theta}(T)+2ta\},\\
 b_\infty(s)&=\max\left\{0,\ \sup_{\theta\in\Delta_k,\,t>0}
                  \frac{s-E_{t,\theta}(T)}{2t}\right\}.
\end{align*}
In particular, for a primitive integral tensor the second identity evaluates the infinite-place term of \eqref{eq:budget} on its unit normalization. Any single measurement and price give an upper bound on $F_\infty(a)$ and a lower bound on $b_\infty(s)$ by replacing $E_{t,\theta}$ with the corresponding measurement maximum.

\begin{corollary}[Arithmetic lower bound on entanglement]\label{cor:arithmetic}
For a primitive integer tensor $T$, $s\ge0$ with $b_\infty(s)<\infty$, every weight vector $\theta\in\Delta_k$ and $t>0$,
\[
 E_{t,\theta}(T)\ge (1+t)s+2t\sum_{\ell\ {\rm prime}}(\log\ell)b_\ell(s).
\]
Here the left side is evaluated on the unnormalized tensor.
\end{corollary}
\begin{proof}
Put $\widehat T=T/\|T\|_2$. The supremum in
\eqref{eq:dual-budget} is at most $b_\infty(s)$, even when this
budget is zero. In that case every numerator is nonpositive and
$s\le E_{t,\theta}(\widehat T)$. In both cases homogeneity gives
$s\le E_{t,\theta}(T)-2t\log\|T\|_2+2t b_\infty(s)$.
Substitute \eqref{eq:budget}.
\end{proof}

\subsection{When does the contraction lower bound attain equality?}

All marginal logarithms in the following statements are taken on
the actual flattening images.

\begin{lemma}[Strict loss under contraction]
\label{lem:bv-strict}
If \(A\) is a local contraction on one leg, \(AT\ne0\), and its
restriction to the flattening image of that leg is not an isometry,
then \(R_t(AT)<R_t(T)\).
\end{lemma}

\begin{proof}
Compress the input and take an optimal scaling \(g\). First suppose
the affected leg is active, and suppress its index. Put
\(B=(g^*g)^{-1}\). On the image of \(A\) use the scaling
\(h=(ABA^*)^{-1/2}\). Since \(hAg^{-1}\) is a coisometry, the
transformed tensor norm cannot increase. The new inverse power
trace is \(\operatorname{Tr}(ABA^*)^{t/\theta}\). The nonzero
eigenvalues of \(ABA^*\) are those of \(B^{1/2}A^*AB^{1/2}\)
after discarding zeros. The latter matrix is bounded above by
\(B\) and differs from it. Eigenvalue monotonicity and strict
increase of the positive power on nonnegative scalars give
\[
              \operatorname{Tr}(ABA^*)^{t/\theta}
                       <\operatorname{Tr}B^{t/\theta}.
\]
This proves strict loss. On a passive leg keep the other optimal
scalings fixed. Their invertibility preserves the flattening image
on the affected leg, so the tensor norm decreases strictly.
\end{proof}

\begin{theorem}[Equality criterion]
\label{thm:bv-equality}
Write \(\sigma_i=\sigma_i(T)\). The following are equivalent:
\begin{enumerate}
\item \(C_t(T)=E_t(T)\).
\item \(E_t(T)=\sum_i\theta_iH(\sigma_i)+t\log\|T\|_F^2\).
\item \(T\) is an eigenvector of
\[
                         \sum_{i\in I}\theta_i(\log\sigma_i)^{(i)}.
\]
\end{enumerate}
In particular, single-copy equality for one positive \(t\) implies
single-copy equality for every positive \(t\).
\end{theorem}

\begin{proof}
Normalize \(T\) and compress the legs. The supremum defining \(C_t\)
is attained by compactness, since the entropy term is bounded and
the norm term tends to \(-\infty\) at zero output. If equality
holds, Lemma~\ref{lem:bv-strict} forces every optimizing contraction
to be isometric on its input support: apply any nonisometric factor
first and use monotonicity for the remaining contractions. This
proves the equivalence of the first two assertions.

For the second assertion take a minimizing scaling and discard its
left unitary factors, writing \(g_i=e^{X_i}\) with \(X_i=X_i^*\).
Put \(X=\sum_i X_i^{(i)}\), taking \(X_i=0\) on passive legs.
Jensen's inequality and, for each $i\in I$, the Gibbs variational formula give
\begin{align*}
 \log\|e^XT\|_F^2&\ge 2\langle T,XT\rangle,\\
 \theta_i\log\operatorname{Tr}e^{-2tX_i/\theta_i}
 &\ge\theta_iH(\sigma_i)-2t\operatorname{Tr}(\sigma_iX_i).
\end{align*}
The linear terms cancel. Equality requires \(T\) to lie in one
eigenspace of \(X\) and
\(X_i=-\theta_i\log\sigma_i/(2t)+c_iI_{d_i}\) for every active leg.
These conditions imply the third assertion. Conversely, under the
third assertion these choices of \(X_i\) realize equality in both
inequalities, proving the second assertion.
\end{proof}

\begin{corollary}[Persistence of strict loss]
If $C_t(T)<E_t(T)$, then $C_t(T^{\boxtimes N})<N E_t(T)$ for every positive integer $N$. More generally, for nonzero $T$ and $S$, equality for $T\boxtimes S$ holds precisely when both factors attain equality.
\end{corollary}
\begin{proof}
On the actual supports the logarithm of a tensor product of positive matrices is the sum of their lifted logarithms. The operator in Theorem~\ref{thm:bv-equality} for the product thus acts as the sum of the two separate operators. Its variance on the normalized product vector is the sum of the two nonnegative variances. A variance vanishes precisely on eigenvectors. Apply the criterion and additivity.
\end{proof}

\subsection{Examples}

For a normalized generalized diagonal tensor
\(T=\sum_j\sqrt{q_j}\,e_j^{\otimes k}\) with \(q_j>0\), the diagonal
measurement gives
\[
                   R_t(T)=(1+t)\log\sum_j q_j^{t/(1+t)}.
\]
Indeed the measurement maximum has law proportional to
\(q_j^{t/(1+t)}\), and the scalings
\(g_i(j)=q_j^{-\theta_i/(2(1+t))}\) give a zero-gap certificate.
The operator in Theorem~\ref{thm:bv-equality} has eigenvalue
\(\log q_j\) on the \(j\)-th diagonal term. Thus every nonuniform
\(q\) gives strict single-copy contraction loss.

For the normalized three-leg tensor
\[
             T=\frac{e_1e_0e_0+e_0e_1e_0+e_0e_0e_1}{\sqrt3},
             \qquad \theta_i=\frac13,
\]
where juxtaposition denotes tensor product, each marginal has
eigenvalues \(2/3,1/3\) in the displayed basis. All three supported
words have the same weighted sum of log eigenvalues. Consequently
\(C_t(T)=E_t(T)=R_t(T)=h_2(1/3)\) for every \(t>0\), although none
of the one-leg marginals is maximally mixed.

%% file: loss.tex
\subsection{The cost of restricting the number of copies}\label{sec:loss}

The two single-copy optimizations behave differently even at the scale of the logarithmic correction. Let
\[
              \Delta_N=N E_t(T)-C_t(T^{\boxtimes N}).
\]
The estimates of \cite[Eq.~(79)]{BV} imply $\Delta_N=O(\log(N+1))$. We give a dichotomy for each fixed tensor and choice of parameters.

\begin{theorem}[Logarithmic loss]\label{thm:loss}
Either $\Delta_N=0$ for every $N$, as characterized in Theorem~\ref{thm:bv-equality}, or
\[
    \frac t2\log N-O(1)\ \le\ \Delta_N
          \le\frac{(1+t)r}{2}\log N+O(1).
\]
Here $r$ is the rank of the covariance of the active local surprisals defined below. Theorem~\ref{thm:readable-loss} below sharpens the lower bound
and determines the coefficient for $r=1$ in the nonzero-loss case.
The constants may depend on the state and the fixed parameters.
\end{theorem}

\begin{proof}
Work on the actual supports and let $E=E_t(T)$. In output singular bases of an optimal scaling, let $M$ be the normalized scaled vector and let $m_i$ be the diagonal of its $i$-th marginal on each active leg. Set
\[
 X_i(j)=-\log m_i(j)\quad(i\in I),\qquad
 L(e)=\sum_{i\in I}\theta_i X_i(e_i).
\]
Take the joint law $|M_e|^2$ on coordinate tuples $e$. The rank $r$ is that of the covariance matrix of $(X_i)_{i\in I}$ under this law. Equation~\eqref{eq:bv-certificate} at equality and $\sigma_i=\tau_i$ give, up to local unitaries,
\begin{equation}\label{eq:tilt}
                 T_e=\exp[(E-L(e))/(2t)]M_e .
\end{equation}
Indeed normalize the active scalings by scalar factors so their inverse power traces equal one. Then the log squared norm of their output is $E/t$. If $L$ is constant on the support, $T$ is proportional to $M$ in these coordinates, and Theorem~\ref{thm:bv-equality} gives equality. Assume henceforth that single-copy equality fails, so $\operatorname{Var}(L)>0$.

Use $X_{i,N}$ and $L_N$ for the sums on $N$ copies. There is a constant $K$ such that the probability of $L_N$ lying in any unit interval under $|M|^{2\otimes N}$ is at most $K/\sqrt N$. Indeed choose two distinct values of positive mass. Condition on the set of positions taking either of those values and the letters outside that set. Except for an exponentially small probability the set has size at least a constant times $N$. The remaining sum is a translated and rescaled binomial variable, and a unit interval meets a bounded number of its atoms, each of mass $O(N^{-1/2})$ by Stirling's formula.

\paragraph{A bound for arbitrary contractions.}
Order each active leg's words by increasing $X_{i,N}$. By a unitary change of output basis make its contraction upper triangular in this order, including for singular contractions. This follows by orthonormalizing nested column spans and extending to a flag. Passive legs have weight zero and may use any ordering. No output letter can have larger surprisal than its input letter on an active leg. Thus for the normalized measurement law $P$ of the output and its squared norm $s$ before normalization,
\[
 \begin{split}
 sP(L_N\ge b)
 &\le \exp(NE/t)\,
   \mathbb E_{|M|^{2\otimes N}}
      [\mathbf 1_{\{L_N\ge b\}}\exp(-L_N/t)]\\
 &\le K'\exp[(NE-b)/t]/\sqrt N .
 \end{split}
\]
The first inequality uses contractivity after projecting the input onto the only words that can contribute. The second sums the interval estimate over $[b+j,b+j+1)$ for integers $j\ge0$.
Set $b_0=NE-t\log s-(t/2)\log N$. Integrating this exponential tail above $b_0$ gives $\mathbb E_P L_N\le b_0+O(1)$. The weighted output marginal entropies are bounded by $\sum_i\theta_iH(P_i)$, by dephasing, and this in turn is at most $\mathbb E_P L_N$ by relative entropy against the product marginal laws $m_i^{\otimes N}$. Adding $t\log s$ proves the first inequality uniformly over all nonzero outputs.

\paragraph{A contraction on a box of typical words.}
The active vector of sums lies almost surely in an affine subspace of dimension $r$. A ball of radius $O(\sqrt N)$ about its mean has probability at least $1/2$ by the second moment bound. Its intersection with this subspace can be covered by $O(N^{r/2})$ boxes with coordinate widths at most one, by covering in orthonormal coordinates within the subspace. Select a box of mass $w\ge c N^{-r/2}$ with lower endpoints $b_i$. Project each active leg onto its interval, and write $b=\sum_i\theta_i b_i$. By \eqref{eq:tilt} the squared output norm on the original input satisfies
\[
                      s\ge w\exp[(NE-b-1)/t].
\]
Write $\Pi=\bigotimes_i\Pi_i$ for the interval projections with identities on passive legs, and $F_i$ for the mode-$i$ flattening. Diagonality of the marginal gives
\[
 \|F_i(\Pi M^{\boxtimes N})\|_{\rm op}^2
 \le \|\Pi_i\sigma_i(M)^{\otimes N}\Pi_i\|_{\rm op}\le e^{-b_i}.
\]
On the selected intervals put $D_j=\exp(-\theta_j X_{j,N}/(2t))$ on active legs and $D_j=I$ otherwise. By \eqref{eq:tilt}, the flattening of $\Pi T^{\boxtimes N}$ is obtained by multiplying the preceding flattening on the left by $D_i$ and on the right by the transpose of $\bigotimes_{j\ne i}D_j$, with overall scalar $e^{NE/(2t)}$. Hence
\[
 \|\sigma_i(\Pi T^{\boxtimes N})\|_{\rm op}
 \le e^{(NE-b)/t-b_i}/s\le e^{1/t-b_i}/w .
\]
Using $H(\rho)\ge-\log\|\rho\|_{\rm op}$ and the lower bound on $s$, the contraction objective is at least $NE+(1+t)\log w-1-1/t$.

\end{proof}

\subsection{The logarithmic coefficient at covariance rank one}

The coefficient depends on which legs can distinguish the levels of
$L$ without consulting the other legs. Even a leg with a uniform
marginal may distinguish those levels.
\begin{theorem}[Locally readable surprisal]
\label{thm:readable-loss}
Fix an optimal scaling as in the proof of Theorem~\ref{thm:loss}
and suppose $\operatorname{Var}(L)>0$.
Call an active leg $i$ readable if, in a marginal eigenbasis
on that leg, there is a function $f_i$ such that
\[
                 L(e)=f_i(e_i)\qquad(M_e\ne0).
\]
Changes of basis within marginal eigenspaces are allowed.
Let $J$ be the set of readable active legs and put
$\beta=\sum_{i\in J}\theta_i$. Then
\[
             \Delta_N\ge
             \frac{t+\beta}{2}\log N-O(1).
\]
If the covariance rank $r$ is one, then
\[
             \Delta_N=
             \frac{t+\beta}{2}\log N+O(1).
\]
In particular, if $r=1$ and all active marginals are
nonuniform, the coefficient is $(1+t)/2$. The error terms are for a fixed state and fixed weights and need not be uniform as the conditional states vary.
\end{theorem}

\begin{proof}
The level spaces of $L$ are the eigenspaces of the sum of the
local observables $-\theta_i\log\sigma_i(M)$ acting on their
respective legs. Thus the eigenbasis choices in the definition can be made
simultaneously. Indeed, changes within marginal eigenspaces
on other legs preserve each level space of $L$ and commute
with the local level projections on the given leg.

\paragraph{The lower bound.}
Fix a tuple $A$ of contractions on $T^{\boxtimes N}$ with nonzero output.
Let $s$ be its squared norm and put
\[
             b_0=NE-t\log s-\frac t2\log N.
\]
Fix $0<\varepsilon<1$. On each readable leg put
\[
 Y_i=X_{i,N}+\varepsilon|f_{i,N}-b_0|,
\]
where $f_{i,N}$ is the sum of the single-copy values.
On the other active legs put $Y_i=X_{i,N}$.
Order the words on each active leg by increasing $Y_i$
and triangularize the contractions as in the proof of
Theorem~\ref{thm:loss}. Write
$Y=\sum_i\theta_iY_i$.
On the input support,
\[
          Y=h(L_N),\qquad
          h(u)=u+\varepsilon\beta|u-b_0|.
\]
The function $h$ is increasing and
$h(b_0+v)=b_0+(1+\varepsilon\beta)v$ for $v\ge0$.
Consequently the same projected-input estimate gives,
for the normalized output measurement law $P$ and $v\ge0$,
\[
 \begin{split}
 sP(Y\ge b_0+v)
 &\le e^{NE/t}
 \mathbb E_{|M|^{2\otimes N}}\!
 \left[
 e^{-L_N/t}
 \mathbf 1_{\{L_N\ge b_0+v/(1+\varepsilon\beta)\}}
 \right]\\
 &\le C s\exp\left(-\frac{v}{t(1+\varepsilon\beta)}
             \right).
 \end{split}
\]
Thus $\mathbb E_P Y\le b_0+O(1)$.

For $i\in J$ the partition sum satisfies
\[
 \sum_x e^{-Y_i(x)}
 =\mathbb E_{m_i^{\otimes N}}
       e^{-\varepsilon|f_{i,N}-b_0|}
 \le C_\varepsilon N^{-1/2},
\]
since $f_{i,N}$ has the law of $L_N$ and the unit-interval
estimate applies uniformly in $b_0$. For the remaining
active legs the partition sum is one. Dephasing and
Gibbs' inequality now give
\[
 \sum_i\theta_i H(\sigma_i(A(T^{\boxtimes N})))
 \le \mathbb E_P Y-\frac{\beta}{2}\log N+O(1).
\]
Adding $t\log s$ proves the lower bound.

\paragraph{The rank-one case.}
Suppose $r=1$. Since $\operatorname{Var}(L)>0$, there are
real constants $a_i,c_i$ such that on the input support
\[
                    X_i=a_iL+c_i .
\]
Since $L$ is nonconstant, $\sum_{i\in I}\theta_i a_i=1$ and
$\sum_{i\in I}\theta_i c_i=0$. Every nonconstant $X_i$ determines
$L$, so its leg is readable.
Choose one such leg $j$. Select a unit interval
$B=[b,b+1)$ of $L_N$-mass $w\ge cN^{-1/2}$ by covering
a central interval of length $O(\sqrt N)$.
The event $L_N\in B$ is implemented by a local projection
on leg $j$, regardless of the sign of $a_j$.

Let $U$ be the resulting unnormalized projection of
$M^{\boxtimes N}$ and let $V$ be the corresponding
projection of $T^{\boxtimes N}$. Then
\[
        \|U\|_F^2=w,\qquad
        s=\|V\|_F^2\ge w e^{(NE-b-1)/t}.
\]
Put $b_i=a_i b+Nc_i$, so that
$\sum_{i\in I}\theta_i b_i=b$.
All words occurring in $U$ satisfy
$|X_{i,N}-b_i|\le |a_i|$.
Inserting the corresponding local projections does not
change $U$. The flattening argument of
Theorem~\ref{thm:loss}, with these bounded interval widths,
therefore gives for each readable leg
\[
                   H(\sigma_i(V))
                   \ge b_i+\log w-O(1).
\]

It remains to show that every unreadable active leg satisfies
\[
                   H(\sigma_i(V))\ge b_i-O(1).
\]
Fix such a leg $i$. Its marginal is $I_d/d$ on its
actual support, and $b_i=N\log d$.
For a single-copy value $\ell$ of $L$, let $M_\ell$
be the projection of $M$ onto $f_j=\ell$ on leg $j$,
and define the unnormalized positive matrices
\[
 R_\ell=\operatorname{Tr}_{\ne i}
                |M_\ell\rangle\langle M_\ell|.
\]
Since $i\ne j$, the cross terms vanish under this partial
trace. In particular
\[
 \sum_\ell R_\ell=I_d/d,\qquad
 \operatorname{Tr} R_\ell=\Pr(L=\ell).
\]
Define a joint probability law by
\[
              K(\ell,\ell')=
                    d\operatorname{Tr}(R_\ell R_{\ell'}).
\]
It has both marginals equal to the law of $L$.

We claim that the covariance of this pair is nonsingular.
Otherwise the two coordinates, having equal nonzero
variance, would be affinely related with slope $1$ or $-1$.
Every diagonal atom has positive mass, excluding slope $-1$.
Slope $1$ would give
$\operatorname{Tr}(R_\ell R_{\ell'})=0$ for all
$\ell\ne\ell'$. The ranges of these positive matrices
would then be mutually orthogonal, making $L$ readable
on leg $i$, a contradiction.

For independent draws from $K$, let $S_N,S'_N$ denote
the two coordinate sums. Nonsingularity gives
\[
                 \Pr(S_N\in B,\ S'_N\in B)=O(N^{-1}).
\]
For completeness, choose three noncollinear atoms of
positive mass. Condition on the positions taking these
atoms and on the letters elsewhere. Except with
exponentially small probability there are $\Omega(N)$
such positions. The two free multinomial counts map to
the sum by an invertible affine map, so a unit square
meets only boundedly many count pairs. Each has
probability $O(N^{-1})$ by Stirling's formula.

Writing $R_U=\operatorname{Tr}_{\ne i}|U\rangle\langle U|$,
the orthogonal labels on leg $j$ give
\[
 R_U=\sum_{\ell_1+\cdots+\ell_N\in B}
             R_{\ell_1}\otimes\cdots\otimes R_{\ell_N}.
\]
Consequently
\[
 \operatorname{Tr}R_U^2
 =d^{-N}\Pr(S_N\in B,\ S'_N\in B)
 =O(d^{-N}/N).
\]
By \eqref{eq:tilt}, the analogous unnormalized matrix
$R_V$ has the same summands multiplied by
$\exp((NE-\sum_n\ell_n)/t)$. Hence
\[
 0\le R_V\le e^{(NE-b)/t}R_U,\qquad
 \operatorname{Tr}\sigma_i(V)^2
 \le \frac{e^{2/t}}{w^2}\operatorname{Tr}R_U^2
 =O(d^{-N}).
\]
The R\'enyi entropy of order two bounds the von Neumann
entropy from below, proving the desired estimate.

Combining the marginal estimates and the bound on $s$
shows that the contraction objective is at least
\[
          b+\beta\log w+t\log s-O(1)
          \ge NE+(t+\beta)\log w-O(1).
\]
Since $w\ge cN^{-1/2}$, this proves the matching upper
bound on $\Delta_N$.
\end{proof}

\begin{remark}[A continuum of coefficients at rank one]
\label{ex:readable-continuum}
Consider the normalized four-party state
\[
 M=\sqrt{\frac13}|0000\rangle
   +\sqrt{\frac16}|1100\rangle
   +\sqrt{\frac12}|1111\rangle .
\]
Give all four legs positive weights and put
$a=\theta_1+\theta_2$.
The first two marginals have probabilities $(1/3,2/3)$
and the last two are maximally mixed.
Let
\[
 g_i=\sigma_i(M)^{-\theta_i/(2t)},\qquad
 T=\left(\bigotimes_i g_i^{-1}\right)M .
\]
By Proposition~\ref{prop:bv-certificate} this is an
optimal scaling with normalized output $M$.

The first two local surprisals agree and are nonconstant,
whereas the other two are constant. Hence $r=1$.
The first two legs are readable. On either remaining leg
the unnormalized marginal matrices conditioned on the
two values $\ell_0,\ell_1$ of $L$ are
\[
       R_{\ell_0}=\operatorname{diag}(1/3,0),\qquad
       R_{\ell_1}=\operatorname{diag}(1/6,1/2).
\]
Their ranges overlap, so neither leg is readable.
Theorem~\ref{thm:readable-loss} gives
\[
                 \Delta_N=\frac{t+a}{2}\log N+O(1).
\]
For fixed $t$, varying the weights and the corresponding input
$T$ therefore realizes every coefficient in $(t/2,(1+t)/2)$
at covariance rank one, with all four weights positive.
\end{remark}

\paragraph{Generalized diagonals.}
For $T=\sum_j\sqrt{q_j}e_j^{\otimes k}$ with $q$ a nonuniform
positive law, the optimal scaling in Section~\ref{sec:bv} has
$m(j)=q_j^{t/(1+t)}/\sum_l q_l^{t/(1+t)}$ on every active leg.
All the active surprisals agree on the support and have positive
variance. Thus $r=\beta=1$, giving
$\Delta_N=(1+t)\log N/2+O(1)$. In this case one can also evaluate
the contraction problem at a fixed copy number.

\begin{proposition}[Exact finite diagonal optimization]
For a normalized generalized diagonal with positive probability vector $q$, set $Q=q^{\otimes N}$ on words. For $z>0$ put $w_x=\min(Q_x,z)$ and $s=\sum_x w_x$. Then
\[
              C_t(T^{\boxtimes N})=
                 \max_{z>0}\{H(w/s)+t\log s\}.
\]
\end{proposition}
\begin{proof}
For any local contractions, on every flattening the ordered squared singular values of the unnormalized output are bounded termwise by the ordered entries of $Q$. This follows by the min--max principle since both matrix multipliers are contractions. Fix the squared output norm $s$ and choose $z$ with the indicated mass. Among nonnegative vectors bounded by $Q$ with sum $s$, $w$ maximizes entropy after normalization: moving mass from a coordinate larger than $z$ to any coordinate below its prescribed value in $w$ increases entropy until $w$ is reached. This bounds all marginal entropies simultaneously. A diagonal filter with entries $\sqrt{w_x/Q_x}$ on the first leg realizes them all.
\end{proof}

\begin{remark}[Different leading coefficients]
Let $T=X_{12}\otimes Y_{34}$ be a four-party state with two independent entangled pairs, each with nonuniform positive Schmidt probabilities. Write $a=\theta_1+\theta_2\in(0,1)$. The contraction objective separates exactly:
\[
 C_t(T^{\boxtimes N})=
 a C_{t/a}(X^{\boxtimes N})+
 (1-a)C_{t/(1-a)}(Y^{\boxtimes N}),
\]
where within each pair one normalizes its weights to sum to one. Indeed every allowed contraction acts on one member of just one pair, and the log squared norms add. Regularizing gives the same identity for $E_t$ per copy. The resulting loss is $\frac{1+2t}{2}\log N+O(1)$ by the Schmidt decompositions and Theorem~\ref{thm:readable-loss}. Thus the coefficient for a single generalized diagonal is not universal.
\end{remark}